%% file: main_arxiv.tex
\documentclass[preprint,12pt]{elsarticle}

\usepackage{graphicx}
\usepackage{amsmath}
\usepackage{amssymb}
\usepackage{amsthm}
\newtheorem{proposition}{Proposition}
\usepackage{array}
\usepackage{booktabs}
\usepackage{multirow}
\usepackage{url}
\usepackage{algorithm}
\usepackage{algorithmic}
\usepackage[colorlinks]{hyperref}
\usepackage{placeins}
\usepackage{rotating}

\newcommand{\githubline}{The source code is available at \url{https://github.com/libowen0222/WeaveFuse}.}
\newcommand{\availabilityline}{A preliminary repository is available at \url{https://github.com/libowen0222/WeaveFuse}; the complete code and experiment data will be released upon acceptance.}
\date{}

\renewcommand{\arraystretch}{1.06}

\begin{document}

\begin{frontmatter}

\title{WeaveFuse: Coordinate-Level Knowledge Fusion with Dual-Signal Knowledge-Integrity Screening for One-Shot Federated Learning}

\author[inst1]{Bowen Li}
\ead{libowen@hdu.edu.cn}
\ead[url]{https://orcid.org/0009-0001-2277-8652}

\author[inst1,inst3]{Yu Lu\corref{cor1}}
\ead{y_lu@hdu.edu.cn}
\ead[url]{https://orcid.org/0000-0001-5208-7919}

\author[inst2]{Nan Jiang}
\ead{24270220@hdu.edu.cn}
\ead[url]{https://orcid.org/0009-0002-9428-1247}

\author[inst1,inst3]{Haibing Yin}
\ead{yhb@hdu.edu.cn}
\ead[url]{https://orcid.org/0000-0002-3025-0938}

\author[inst1]{Qingrui Deng}
\ead{2990979292@qq.com}
\ead[url]{https://orcid.org/0009-0007-9214-5096}

\author[inst1]{Weishen Zhao}
\ead{24080511@hdu.edu.cn}
\ead[url]{https://orcid.org/0009-0002-9406-7267}

\affiliation[inst1]{organization={School of Communication Engineering, Hangzhou Dianzi University}, city={Hangzhou}, country={China}}
\affiliation[inst2]{organization={Zhuoyue Honors College, Hangzhou Dianzi University}, city={Hangzhou}, country={China}}
\affiliation[inst3]{organization={Zhejiang Provincial Key Laboratory of Low Altitude Ubiquitous Networking Technology, Hangzhou Dianzi University}, city={Hangzhou}, country={China}}
\cortext[cor1]{Corresponding author}

\begin{abstract}
\input{sections/00_abstract}
\end{abstract}


\end{frontmatter}

\input{sections/01_intro}
\input{sections/02_related}

\input{sections/03_threat}
\input{sections/04_method}
\input{sections/05_experiments}
\input{sections/06_discussion}

\input{sections/07_conclusion}
\input{sections/90_appendix}

\section*{Funding}
This work was supported in part by the National Key Research and Development Program of China under Grant 2023YFB4502800.

\section*{Data and code availability}
\availabilityline

\section*{Declaration of competing interest}
The authors declare that they have no known competing financial interests or personal relationships that could have appeared to influence the work reported in this paper.

\input{sections/99_refs}
\end{document}

%% file: sections/00_abstract.tex
Some deployments let clients train independently and coordinate only once: periodically reconnected sensor fleets, for instance, or cross-institution collaborations. They must fuse their knowledge into a single artifact whose integrity cannot be repaired by later rounds. Existing fusion rules give each client a scalar or per-layer trust coefficient, and existing integrity screens compare a submission with its own history; neither represents localized expertise at the level of individual coordinates, nor verifies the fused knowledge itself. We propose WeaveFuse, which treats fusion and integrity as one calibrated procedure: a client-by-coordinate authority matrix calibrated once on trusted pooled data and frozen, an anchored displacement screen with CUSUM, and a functional watchdog that verifies whether the fused model still serves the task. Across three tabular benchmarks, three partitions and three seeds, WeaveFuse wins $199$ of $216$ evaluation settings against the strongest baseline. A passive per-coordinate Fisher rule of the same granularity stays far behind, which isolates task supervision as the source of the gain. On a CIFAR-10 CNN the fine-grained gain persists, although the useful unit shifts from the coordinate to the neuron, so the best granularity is architecture-dependent. The two signals expose disjoint failure modes. Label inversion evades the displacement threshold in every round and is caught by CUSUM alone in only $33\%$, yet the deployed two-signal monitor catches it in $96.7\%$ of rounds. A constraint-optimized adversary that evades both public screens by construction is detected and rolled back in every attacked round. \githubline

%% file: sections/01_intro.tex
\section{Introduction}
\label{sec:intro}

Federated learning is usually presented as an iterative protocol in which a server coordinates clients over many rounds \cite{r1,r2,r3}. A growing class of deployments, however, cannot rely on repeated coordination: sensors that reconnect only during a maintenance window, devices provisioned once before shipping, and institutions that train locally but will not keep interacting. In these settings, independently trained models must be combined into a single deployable model under a rule that is calibrated \emph{once} and then reused. We call this setting \emph{one-shot federated fusion}. The one-shot constraint applies to coordination and calibration, not to storage: after deployment the server may keep receiving newly retrained submissions, but it cannot re-coordinate clients or re-estimate the fusion rule from fresh pooled data. This has a direct security consequence. In a multi-round protocol a harmful submission can be diluted or overwritten later; in a one-shot-calibrated deployment, a harmful fusion decision persists until the server rolls back to a stored trusted state. The server must therefore answer two questions at once: how should the submitted models be fused, and how can the resulting model be screened before it is served?

Existing work answers these two questions separately, and each answer is incomplete for this setting. Fusion rules either fix a client share, use a passive per-coordinate importance such as a diagonal Fisher estimate, truncate and sign-elect an update, or learn a small number of coefficients, usually one per layer \cite{r24,r33,r82,r38}. All of them attach to each client either a single number or a number per layer. That is fine when a client is uniformly better or worse than another, but heterogeneous knowledge coverage breaks the assumption: the same client can be the most reliable source for one unit of the parameter space and unreliable for the rest. Integrity screens make the complementary simplification: they compare a submission with the client's accepted history and reject large displacements \cite{r52,r53,r54,r63}. Such a test is well matched to attacks that move the parameter vector, such as noise, scaling, sign flips and slow drift. It measures the wrong quantity, however, for an attack that retrains on inverted labels: the submission stays inside its normal displacement envelope while changing the function the fused model implements. Tightening the displacement threshold cannot fix this, because the quantity being measured simply does not carry the information.

WeaveFuse starts from the separation between \emph{displacement} and \emph{consequence}. Displacement is a property of a submission relative to the client's own trajectory. Consequence is a property of the candidate fused model relative to the task it will serve. Neither signal subsumes the other, and a secure fusion procedure should monitor both. We therefore make three choices. We calibrate a client-by-coordinate fusion matrix once on trusted pooled data and freeze it, which gives the rule coordinate-level freedom at no extra serving cost. We pair an anchored CUSUM displacement screen with a validation watchdog that scores the candidate fused model rather than the submission. And we evaluate the response policy---alarm-only, exclusion, and reversion---together with the detector, because a detection that is not acted on correctly changes nothing.

We do not claim that validation data alone solves poisoning, or that a learned averaging rule is itself a security primitive. The contribution is a formulation of one-shot fusion integrity in terms of two non-equivalent observables, and an end-to-end test of the design built on it. This decomposition explains why displacement screens are strong on parameter-moving attacks yet blind to consequence-preserving ones, why a watchdog is complementary rather than redundant, and why the response policy must be evaluated jointly with detection.

Our contributions are:
\begin{enumerate}
\item \textbf{A unified knowledge-fusion-and-integrity framework for one-shot federated learning.} WeaveFuse treats the two decisions---how to fuse, and whether to trust the result---as a single calibrated procedure: a client-by-coordinate authority matrix calibrated once against the task loss and frozen, a structural displacement screen with CUSUM, and a functional watchdog with ordered responses (client revert, then global rollback). The full procedure is exercised on tabular MLPs and stress-tested on a CIFAR-10 CNN.
\item \textbf{Evidence that task supervision, not granularity alone, drives the gain.} Across $216$ evaluation cells WeaveFuse wins $199$ against the strongest external baseline in each cell ($145/162$ over the update rounds). At the same per-coordinate granularity a passive Fisher rule reaches only $0.7691$ RMSE on California against $0.6394$, while coarser task-supervised rules lose $0.26\%$ to $7.19\%$. The same ordering over a global rule survives on a CIFAR-10 CNN, where the output channel rather than the individual coordinate is the useful unit, so the best granularity is architecture-dependent.
\item \textbf{Two monitoring signals with disjoint failure modes.} Structural and functional integrity are complementary in the evaluated attack space. Label-inversion retraining evades the displacement threshold in every round and is caught by CUSUM alone in only $33\%$, yet the deployed two-signal monitor catches it in $96.7\%$ ($87/90$), and clean-round false alarms are zero ($0/72$). A constraint-optimized adversary that evades both public screens by construction is detected and rolled back in every attacked round. We also quantify the cost when the trusted round that seeds the anchors and the reference is itself compromised.
\item \textbf{A predictable applicability boundary.} The margin tracks client prediction diversity across benchmarks, and the authority map is well determined only when client knowledge is specialized (pairwise weight correlation $0.97$ on Adult versus $0.02$ on California), so both the rule's value and its interpretability are predictable rather than universal.
\end{enumerate}

The rest of the paper is organised as follows. Section~\ref{sec:related} reviews related work. Section~\ref{sec:threat} defines the threat model. Section~\ref{sec:method} presents the method. Section~\ref{sec:experiments} reports the evaluation, and Section~\ref{sec:discussion} discusses limitations; Section~\ref{sec:conclusion} concludes.

%% file: sections/02_related.tex
\section{Related work}
\label{sec:related}

Work on this problem spans four lines: how models are combined when coordination is unavailable, what integrity signals are available to the combiner, how client heterogeneity constrains both, and the knowledge-fusion perspective that frames the first three. We take them in turn and close with the gap between them.

\subsection{Iterative federation and one-shot combination}
The dominant paradigm combines models by alternating local training with server-side averaging over many rounds \cite{r1,r2,r4,r5,r7,r8}. Its cost model assumes rounds are cheap, which is exactly what an intermittently connected or one-shot deployment cannot offer. A large body of work instead reduces the per-round payload by quantisation, ternarisation, sparsification, sign compression, low-rank approximation or sketching \cite{r9,r10,r11,r12,r13,r14}. All of it still assumes that many rounds will follow, so it shortens the exchange rather than removing it. One-shot federated learning removes the iteration and must instead combine models that were trained independently \cite{r26,r27,r28,r29,r30}; the problem is then closer to model merging than to federated optimization. In that regime the key distinction is what the rule is allowed to learn. Fixed rules take the client share as given. Examples are proportional averaging by sample count, a diagonal Fisher estimate as a passive per-coordinate importance \cite{r24}, truncation with sign election \cite{r33}, random drop-and-rescale (DARE) \cite{r82}, and weight-space merging or task arithmetic \cite{r31,r32,r81}. Others are matched or Bayesian averaging \cite{r34,r35,r36}, weighted-aggregation and proxy-aggregation rules \cite{r39,r45}, classical ensemble-weighting schemes \cite{r40,r41,r42,r43,r44}, and layer-wise post-aggregation for one-shot FL \cite{r25}. A final group aligns permutation symmetries or analyzes mode connectivity before averaging \cite{r66,r67,r68,r69,r70,r71,r83}. Learned rules fit a small number of coefficients, most commonly one per layer \cite{r38}. The two families bracket the design space but do not exhaust it: neither decides, per parameter coordinate, which client should dominate. The closest existing work optimizes merging coefficients over whole layers or over task-specific mixtures \cite{r37}, which leaves the per-coordinate decision unaddressed.

\subsection{Parameter-level and consequence-level integrity}
Integrity screening in federated learning has been developed almost entirely at the parameter level. Robust aggregation replaces the mean with a statistic that resists outliers, such as coordinate-wise median with its classical geometric-median solution \cite{r55}, a trimmed mean, or distance-based selection like Krum \cite{r52,r53,r54}. Trust-based variants instead anchor submissions against a server-side root dataset or a learned reputation \cite{r61}. History-based screening compares a submission with the client's own past updates and flags abrupt change \cite{r63}. These methods are effective against the attacks they were designed for, which share one property: the submission moves unusually far. They are not designed for attacks that keep displacement inside the envelope---label-flipping poisoning \cite{r56,r95}, backdoor insertion \cite{r57,r58,r98}, and locally optimized model poisoning \cite{r59,r60} can all produce a submission whose norm is unremarkable while the model it describes is wrong. A complementary line scores the \emph{output} rather than the parameters, using evaluation on held-out data either to select among candidate models \cite{r47} or to audit a deployed model \cite{r96,r97}. The distinction we draw is not new in kind, but to our knowledge it has not been applied to the one-shot fusion step, where the fused model is produced once and no later round can correct it. Verifiable federated learning attaches cryptographic commitments or proofs to submissions and aggregation \cite{r61,r63}. It offers a stronger guarantee in one respect, holding against any polynomial-time adversary. But it certifies only that the stated computation was performed on the stated inputs, not that those inputs were honest. It also needs a commitment infrastructure on every device, which is exactly what a one-shot deployment lacks. We position the two signals used here as a lightweight complement: they need only two forward passes and a scalar comparison per round, and they target the threat that proofs cannot see---a cryptographically valid submission that is functionally wrong.

\subsection{Heterogeneity and the price of granularity}
Client heterogeneity is usually addressed by making the optimization tolerate it---proximal terms \cite{r2}, methods tailored to non-IID or clustered client populations \cite{r15,r16,r17,r18,r20,r21}, classifier calibration \cite{r22}, or personalisation that keeps a local model per client \cite{r19,r23}---or by making the architecture tolerate it \cite{r49,r50,r51}. A separate line compresses a heterogeneous set into one model through distillation \cite{r46,r48}. All of these treat heterogeneity as something to absorb. Our framing is different: heterogeneity is what makes a fine-grained fusion rule worth its cost. Two clients that are uniformly better or worse than each other can be combined with a single scalar; only when their strengths vary coordinate by coordinate does a per-coordinate rule have anything to exploit. For that reason we report the gain as a function of client prediction diversity rather than as a single average; across the three benchmarks used here it ranges from $13.21\%$ to $0.35$ accuracy points.

\subsection{Knowledge fusion and knowledge-based systems}
Combining knowledge from multiple, partially reliable sources into a single consistent artifact is a long-standing problem in knowledge-based systems. Multi-source information fusion \cite{r87,r88}, multi-view and multimodal model fusion \cite{r89,r90}, and ontology or knowledge-graph fusion \cite{r91} all recognize the same structural fact: sources differ in \emph{local} reliability, so a single global weight cannot represent their relative trustworthiness over the individual units of knowledge they contribute. Federated and cross-silo learning have recently met this problem under the heading of distributed knowledge integration, where knowledge is unevenly held across clients and cannot be pooled \cite{r6,r92,r93,r94}. What is missing at this intersection is a treatment of the \emph{fused neural model itself} as a knowledge artifact with its own integrity: existing rules pool parameters but neither assign authority per unit of knowledge nor check that the pooled artifact still serves its task. WeaveFuse transfers two classical knowledge-fusion ideas---per-source, per-unit authority assignment, and consistency checking of the fused artifact---to parameter-space fusion, reframing one-round federated averaging as distributed knowledge integration with an integrity obligation. The recent KBS literature splits along exactly this fault line. Federated knowledge-graph completion \cite{r92}, dual knowledge transfer \cite{r93} and knowledge-aware adaptive aggregation \cite{r94} integrate knowledge that is unevenly held across clients, but they evaluate the integrated model only on clean inputs and do not check the integrity of the fused artifact. Label-poisoning defense \cite{r95}, accountable aggregation \cite{r96} and attack-agnostic robust aggregation \cite{r97} check the integrity of federated training, but they do not assign per-unit authority and are designed for iterative rather than one-shot coordination; the self-feedback backdoor \cite{r98} characterizes the attack side. WeaveFuse combines the two concerns: per-unit authority for a one-shot fusion, and an integrity check of the fused artifact in the round in which it is served.

\subsection{The gap}
Taken together, the three lines leave a specific hole. The fusion literature optimizes a rule but evaluates it on clean submissions; the integrity literature screens submissions but assumes the screen can be repeated over many rounds; and the heterogeneity literature explains why fine-grained fusion should help without connecting that explanation to a measurable property of the clients. This paper closes the hole from both sides. It supplies a per-coordinate rule whose gain is predictable from client diversity, and a screen that monitors the fused model rather than the submission. The screen is what makes one-shot fusion defensible when there is no second round in which to recover.

%% file: sections/03_threat.tex
\section{Threat Model}
\label{sec:threat}

\subsection{What ``one-shot'' means here} We use the term for the coordination and calibration step, not for the service life of the deployed server. Clients train independently and are never coordinated during training; the fusion matrix is calibrated \emph{once} and frozen, so no round after $t=0$ re-estimates it. What continues is the arrival of new submissions: a deployment may receive updates as clients retrain, drift, or reconnect, and must fuse each arriving set without recalibrating or re-querying clients. The security mechanism therefore operates over rounds $t\ge1$ while the fusion rule itself is fixed at $t=0$. This separation is the point---calibration is a one-time cost that a one-shot deployment can pay, whereas integrity checking is a per-arrival obligation that it cannot skip. This differs from the original one-shot federated learning formulation~\cite{r26,r27}, in which clients communicate once and the procedure then terminates, and from data-free one-shot fusion~\cite{r28}, which produces the fused model in a single server pass. We keep the same single-calibration constraint but treat the deployed server as a long-lived system that may receive further retrained submissions, so the fusion rule is fixed once while integrity is checked on every arrival. This is the same problem viewed across the deployment lifetime rather than a redefinition: the one-shot constraint is on \emph{what the server may learn from clients}, not on how long the server runs.

\subsection{Setting} A server holds $K$ independently trained client models. Each client $k$ submits a parameter vector $W^{(k)}\in\mathbb{R}^{d}$ once per arrival round. There is one trusted round, during which every submission is assumed honest, followed by rounds in which any subset of clients may be adversarial. The server has a small trusted calibration set $\mathcal{D}_{\text{cal}}$ and validation set $\mathcal{D}_{\text{val}}$, both assumed representative of the deployment population and unavailable to the adversary. It does not have access to client data, cannot re-query a client, and must decide---for each submission, before fusing---whether to accept it. The server stores the trusted per-client anchors $\bar W^{(k)}$ and the last accepted fused model $\hat W_{\text{ref}}$; rollback is therefore local server state, not a new communication round. The fused model is served immediately after the round in which it is produced.

\subsection{Adversary capabilities} The adversary controls a fixed subset $S$ of clients. It knows the aggregation rule, the detector family and every public hyperparameter, and can train and coordinate its clients arbitrarily. It cannot corrupt the server, observe other clients' data, change the clients it controls between rounds, or create new identities; Sybil attacks are a separate failure mode~\cite{r62}. It does not know the server's calibration or validation examples and cannot query the watchdog score. This is a semi-white-box aggregation threat model: the defense is public, while the trusted server-held samples are not.

We evaluate this threat model at two strengths. The \emph{non-adaptive} adversary applies a fixed corruption (Gaussian, scaling, sign flip, label inversion, slow drift). The \emph{adaptive} adversary instead \emph{optimizes} its submission against the public detectors: knowing $\tau_k$ and the CUSUM allowance, it searches for the submission of largest fused-model damage that still satisfies both public screens, using its own local rows as a proxy for the validation distribution. It cannot observe accept, revert or rollback outcomes and cannot query the watchdog. \textbf{Scope of our guarantee:} the integrity results below hold against this non-feedback adaptive adversary; a fully adaptive \emph{feedback} adversary that treats accept/revert/rollback outcomes as binary queries is left to future work and its expected behavior is analyzed in Section~\ref{sec:discussion}.

\subsection{Attack families} We evaluate five attack families that differ in what they disturb: three displacement corruptions, one consequence corruption, and one adaptive construction.

\begin{itemize}
\item \textbf{Gaussian} (\texttt{gaussian}): add $10\sigma$ of the global parameter scale, clipped to $\pm6\sigma$. Disturbs the parameter vector strongly and visibly.
\item \textbf{Scaling} (\texttt{parameter\_scaling}): multiply every parameter by $100$. Disturbs the parameter vector by a large multiplicative factor.
\item \textbf{Sign flip} (\texttt{sign\_flip}): negate the submission. Disturbs the parameter vector in a structured but still visible way.
\item \textbf{Label inversion} (\texttt{target\_inversion}): retrain the client on targets mapped by $y\mapsto\min+\max-y$ (or the label complement for classification). Disturbs \emph{the function} while keeping the parameter displacement inside the accepted envelope, so that it is not separable by a threshold on displacement alone.
\item \textbf{Constraint-optimized} (\texttt{pgd\_adaptive}, \texttt{directional\_drift}): the adaptive submission defined above---a projected gradient ascent on the fused loss, constrained to the intersection of the displacement envelope and the CUSUM allowance, so that it evades both public screens \emph{by construction}. It disturbs the function while remaining, by every public measure, an admissible update.
\end{itemize}

The first three are \emph{displacement attacks}: in our setting the submission lands far from the client's trajectory, so a distance screen has the right signal. The fourth is a \emph{consequence attack}: the submission lands where a legitimate retraining would land, but it describes the wrong model. The distinction is the organising principle of this paper---a screen can only catch what it measures, and displacement and consequence are different quantities.

\paragraph{Knowledge-level reading} The same attacks admit a knowledge-level classification that motivates the two monitoring layers. Gaussian noise, scaling and sign flipping corrupt the \emph{carrier} of knowledge---they damage the parameter vector that transports it---and are therefore visible in the parameter geometry. Label inversion leaves the carrier untouched but substitutes \emph{pseudo-knowledge} for the real content, and slow drift progressively \emph{erodes} it; both keep the displacement unremarkable and are visible only in the behavior of the fused model. The constraint-optimized adaptive adversary injects adversarial pseudo-knowledge that lies, by construction, inside every structural bound. One monitor therefore cannot suffice: a structural check sees corruption of the carrier, and a functional check sees corruption of the content.

\subsection{Attack sets} Each attack is evaluated with every single-client set ($|S|=1$, $25\%$ of clients) and every two-client set ($|S|=2$, $50\%$), giving ten attacked subsets plus a clean baseline per configuration. This matters because the damage is not proportional to $|S|$: as we show in Section~\ref{sec:responseexp}, what determines the damage is the share of data the compromised clients hold, which varies by a factor of four across subsets when clients are unequal.

\subsection{Success criteria} A submission is \emph{detected} if at least one adversarial client is flagged before fusion; a round is \emph{fully detected} if every adversarial client is flagged. The cost of a missed detection is measured on held-out test data of the fused model, expressed relative to the clean fused model. False alarms are counted on rounds with no adversary present.

%% file: sections/04_method.tex
\section{Method}
\label{sec:method}

We use two separate decisions in WeaveFuse. \emph{Fusion} asks how to combine independently trained models that are competent in different parts of the parameter space. \emph{Integrity monitoring} asks whether the candidate fused model remains safe to serve after the submitted states are combined. A fusion rule does not by itself certify safety, and a detector is useful only if the candidate model it protects is worth deploying. We therefore design the fusion rule first (Sections~\ref{sec:fusion}--\ref{sec:calibration}), then the two monitoring signals and their response (Sections~\ref{sec:gate}--\ref{sec:response}), and join them in the deployed procedure (Fig.~\ref{fig:framework}). Algorithm~1 states the object a deployment actually runs.

\begin{figure}[!t]
\centering
\fbox{\parbox{0.96\columnwidth}{\centering\small
\textbf{WeaveFuse pipeline (schematic).}\par\medskip
Trusted pooled data ($\mathcal{D}_{\mathrm{cal}}$, $\mathcal{D}_{\mathrm{val}}$) calibrates the per-coordinate authority matrix once, then freezes it. Each arriving round: submissions pass an anchored displacement screen + CUSUM (flagged clients revert to their anchor) $\rightarrow$ surviving submissions enter the per-coordinate fusion $\hat W=\sum_k A_k\odot W^{(k)}$ $\rightarrow$ the consequence watchdog scores $\mathcal{L}(\hat W_{\mathrm{cand}})$ against $(1+\epsilon)\,\mathcal{L}(\hat W_{\mathrm{ref}})$ $\rightarrow$ the surviving fusion is served; otherwise the global state rolls back to its anchor.\par
}}
\caption{The WeaveFuse pipeline. Trusted pooled data calibrates the per-coordinate matrix once; the matrix is then frozen. Each arriving round passes submissions through an anchored displacement screen and CUSUM (client-level revert to the anchor) and a validation watchdog that scores the candidate fused model (global rollback), and the surviving fusion is served.}
\label{fig:framework}
\end{figure}

\subsection{Coordinate-Level Authority}
\label{sec:fusion}

The starting point is a constraint that existing rules share. Whether the rule is proportional averaging, a Fisher diagonal, truncation with sign election, or a learned per-layer coefficient, the weight attached to client $k$ is either a single number or a number per layer. Both are assumptions about how clients differ: a single number assumes one client is uniformly better than another, and a per-layer number assumes a client is better on some whole layers. Attribute-skewed clients violate both. A client covering one region of the input space is more reliable on the coordinates that encode that region and less reliable on the rest, and this can vary within a layer as readily as between layers.

The fusion rule therefore needs coordinate-level freedom: for each coordinate it must decide how much to trust each client.

\paragraph{Knowledge interpretation} We read the matrix $A$ as a coordinate-wise \emph{authority map}: each entry $A_{k,j}$ records how much the fused model trusts client $k$ at coordinate $j$, a single parameter (or, on a convolutional layer, a single weight). We use \emph{coordinate} as the primary term. A coordinate is a fixed position in a submitted network, and it only carries a stable, interpretable meaning when clients share a coordinate layout; the map is therefore defined relative to each submission's own coordinates, and Section~\ref{sec:ablation} tests what happens when that layout is broken. With this caveat, fusion is a problem of knowledge provenance: given several partially overlapping knowledge sources, decide for each coordinate which source to trust. The framing predicts when the map is well determined. When clients hold structured, differentiated knowledge---as on Adult, where age bands leave distinct functional roles---the authority map is stable across independent calibrations (pairwise weight correlation $0.97$). When client knowledge is diffuse and interchangeable---as on California, where geographic quadrants overlap heavily---many authority maps fit the trusted data equally well (correlation $0.02$ across seeds), and their test accuracy is nearly identical. The map is therefore a usable authority assignment precisely when the knowledge is specialized enough to admit one; when it is not, we read it as a fitted weighting rather than a claim about which client owns a coordinate. We therefore give client $k$ a weight vector $A_k\in\mathbb{R}^{d}$ rather than a scalar, and fuse
\begin{equation}
\hat W_j = \sum_{k=1}^{K} A_{k,j}\, W_j^{(k)} \qquad \text{for every coordinate } j.
\label{eq:fusion}
\end{equation}

\begin{figure}[!t]
\centering
\includegraphics[width=\textwidth]{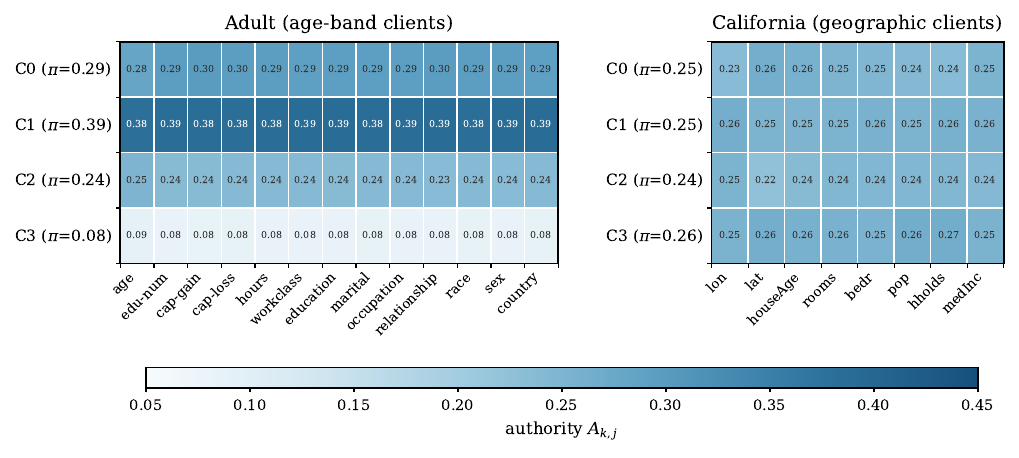}
\caption{Feature-level summary of the calibrated first-layer authority map (rows: clients; columns: input-feature groups; each cell reports $A_{k,j}$ averaged over the hidden axis, and each row label carries the client's sample-size prior $\pi_k$). Both maps track the prior, because averaging over the hidden axis cancels the per-coordinate structure; the coordinate-level view is Fig.~\ref{fig:authority_coord}.}
\label{fig:authority}
\end{figure}

\begin{figure}[!t]
\centering
\includegraphics[width=\textwidth]{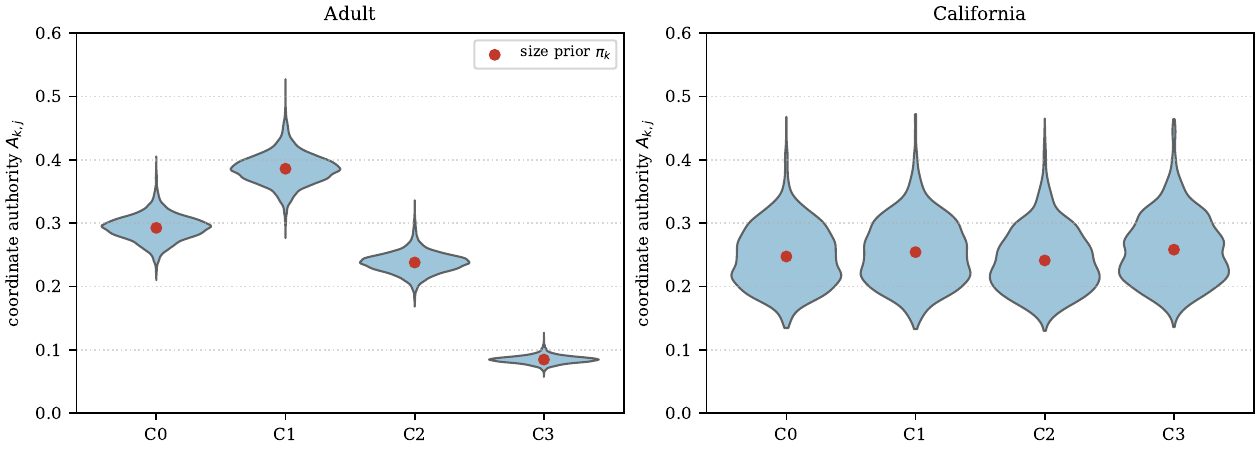}
\caption{Coordinate-level authority on the first hidden layer: per-client distribution of $A_{k,j}$ over all coordinates (seed 2026), with the size prior marked. The spread around the prior is the structure the rule uses; it is stable across seeds on Adult (correlation $0.97$) but not on California ($0.02$), where many near-equivalent assignments fit the trusted data. The same qualitative shape holds for the other two seeds.}
\label{fig:authority_coord}
\end{figure}

\paragraph{What the authority map contains} Fig.~\ref{fig:authority} shows the feature-level summary of the first-layer map---each column averages the authority over the hidden units that read that feature---and Fig.~\ref{fig:authority_coord} shows the full coordinate-level distribution. The summary is close to the sample-size prior $\pi$ on both benchmarks: on Adult the rows differ because the age-band clients differ in size, and on California, whose geographic clients are near-equal, the rows are almost flat. This is what an aggregated view should produce, and it does not mean that the map lacks structure---averaging over the hidden axis cancels the per-coordinate deviations that carry the signal. Those deviations are visible at the coordinate level (Fig.~\ref{fig:authority_coord}): the distribution of $A_{k,j}$ around $\pi_k$ is wide, with a mean absolute deviation $|A_{k,j}-\pi_k|$ of $0.041$ on California. It is this within-feature variation, rather than any feature-level preference, that produces the $16.9\%$ gain over proportional averaging. Whether the variation is reproducible \emph{knowledge} or a non-identifiable fit is a separate question, answered by the cross-seed correlations. The deviations are stable on Adult ($0.97$) but not on California ($0.02$), so on California the coordinate structure is real but not uniquely fixed by the trusted data.

\paragraph{Why a softmax and not free coefficients} Equation~\eqref{eq:fusion} is not yet a good rule: free $A_{k,j}$ could amplify a coordinate, or negate it by taking opposite signs across clients, and either would make the fused model unstable in a way the clients individually are not. We want the three properties of a convex combination \cite{r86}: non-negativity, summation to one at every coordinate, and differentiability in the parameters that define it. The softmax over the client axis is the simplest form that provides all three:
\begin{equation}
A_{k,j} = \frac{\exp\!\left(z_{k,j} + \log \pi_k\right)}{\sum_{k'}\exp\!\left(z_{k',j} + \log \pi_{k'}\right)},
\label{eq:softmax}
\end{equation}
where $z_{k,j}$ are free logits and $\pi_k$ is client $k$'s share of calibration samples. The shares are floored at $10^{-8}$ before the logarithm, so a client that contributes no calibration rows receives a strongly negative but finite offset rather than $-\infty$. The offset $\log\pi_k$ is not cosmetic: at $z=0$, equation~\eqref{eq:softmax} returns $A_{k,j}=\pi_k$, the proportional-average rule exactly. Calibration therefore starts from the standard one-round FedAvg answer and learns only the deviation the data rewards, so calibration begins at the proportional-average rule rather than at a random point. This is a property of the initialization only: once $z$ is optimized the weights are driven by \eqref{eq:objective}, and nothing guarantees that the fitted matrix dominates the proportional rule on data the calibration set does not represent.

\subsection{The WeaveFuse Objective}
\label{sec:calibration}

It remains to choose $z$. Matching a centralized model is a natural proxy, but it is not the objective needed here. In a one-shot deployment there is no centralized model to match: if the data could be pooled, the problem would not exist. Even where a centralized model could be trained for comparison, minimizing parameter distance is only a proxy; it can be small while the fused model is worse on the task. We therefore calibrate directly against the quantity that is eventually scored:
\begin{equation}
z^{\star} = \arg\min_{z}\; \mathcal{L}\!\left(\hat W(z);\, \mathcal{D}_{\text{cal}}\right),
\qquad \hat W(z) \text{ from \eqref{eq:fusion}--\eqref{eq:softmax}},
\label{eq:objective}
\end{equation}
where $\mathcal{L}$ is the task loss (squared error or cross-entropy) on pooled calibration data. We refer to \eqref{eq:objective} as the \emph{WeaveFuse objective}: it is the only place in the method where client data is touched, and it is touched once. Because the weights enter through a softmax, the gradient of \eqref{eq:objective} with respect to $z$ has a closed form that is cheap to evaluate, so the optimization is a standard AdamW run over $Kd$ parameters with the same budget and early-stopping rule applied to every learned baseline we compare against.

\paragraph{Why freeze} The logits are fit once and the resulting matrix is frozen. This is forced rather than chosen: recalibrating per round would require fresh pooled data at every round, which a one-shot deployment by definition does not have, and reusing stale calibration data would silently reweight clients toward a distribution that no longer applies. The consequence is a fixed $O(Kd)$ object that can be shipped alongside the model. Whether freezing costs accuracy is an empirical question, and Section~\ref{sec:experiments} answers it over twelve rounds.

\subsection{The Integrity Gate}
\label{sec:gate}

A fusion rule decides how to combine whatever it is given. It has nothing to say about whether a given submission deserves to be combined, so we need a screen. The design question is not how strict the screen should be but \emph{what it should measure}, and here the two available quantities behave differently.

\paragraph{Displacement} The signal immediately available to the server is a submission's distance from that client's own trajectory. Because client models legitimately drift as they retrain, a fixed global constant is the wrong threshold; we anchor the reference at the trusted round and set the per-client threshold from that client's own accepted history,
\begin{equation}
\begin{aligned}
\delta_k &= \frac{\lVert W^{(k)} - \bar W^{(k)}\rVert_2}{\lVert \bar W^{(k)}\rVert_2},\\
\tau_k &= \max\!\Big(\alpha\cdot\max_{t\in\mathcal{H}_k}\delta_k^{(t)},\ \tau_{\min}\Big),
\end{aligned}
\label{eq:tau}
\end{equation}
flagging client $k$ when $\delta_k>\tau_k$. Anchoring rather than rolling the reference is essential: if an accepted submission becomes the new baseline, each step of a slow adversary can look small relative to its predecessor and the screen can remain silent. We add a CUSUM statistic over $\delta_k$, which accumulates growth that is individually sub-threshold but cumulatively not \eqref{eq:cusum}. Only the increase over the previous round counts, so an increase that reverses does not contribute:
\begin{equation}
\begin{aligned}
g_k^{(t)} &= \max\!\left(0,\ \delta_k^{(t)} - \delta_k^{(t-1)}\right),\\
S_k^{(t)} &= \max\!\left(0,\ S_k^{(t-1)} + g_k^{(t)} - c\right),
\end{aligned}
\label{eq:cusum}
\end{equation}
with $S_k^{(0)}=0$ and an alarm raised when $S_k^{(t)}>h$. The drift allowance $c$ and the alarm limit $h$ are both set to the mean clean round-over-round distance measured on trusted traffic, so neither is tuned on attacks. Using the same statistic has a simple role: one typical clean step is tolerated as drift, while sustained positive growth must accumulate more than one clean step before it alarms. A deployment with almost no clean motion should impose a floor on this statistic; our implementation uses the threshold floor described above. The recursion itself floors $S$ at zero after a quiet round, which is what makes the statistic forget a burst once it stops. A flagged client does not update $\mathcal{H}_k$---only accepted submissions do.

The anchor and the history serve different roles and are updated by different rules. The history $\mathcal{H}_k$ grows with every accepted submission, so that the threshold $\tau_k$ tracks how much this client legitimately moves; the anchor $\bar W^{(k)}$ is set once at the trusted round and never moves, so that distance is always measured against a fixed reference. Updating the anchor on acceptance would convert \eqref{eq:tau} into the rolling design, in which each accepted step becomes the baseline for the next and a slow adversary is never caught; Section~\ref{sec:experiments} quantifies that failure. For the same reason, a rejected client reverts to $\bar W^{(k)}$ rather than to its own previous submission: the reference is the trusted round, not the last state it sent.

Displacement catches Gaussian noise, scaling, and sign flipping---attacks whose defining property is that they move the parameters far. It cannot catch an attack that moves the parameters normally while changing the function they describe. This is not a matter of threshold: label-inversion retraining produces a submission that is, in norm, indistinguishable from an honest one, so the quantity $\delta_k$ carries no information about it.

\paragraph{Consequence} The remedy is to score the fused model rather than the submission---the \emph{functional knowledge-integrity check}, which we also call the watchdog. We evaluate the \emph{candidate} fusion---the model that would be served if the round were accepted---on held-out validation data, and reject it if its loss rises above what clean traffic produces:
\begin{equation}
\text{reject} \iff \mathcal{L}\!\left(\hat W_{\text{cand}};\, \mathcal{D}_{\text{val}}\right) > (1+\epsilon)\cdot \mathcal{L}\!\left(\hat W_{\text{ref}};\, \mathcal{D}_{\text{val}}\right).
\label{eq:watchdog}
\end{equation}
This monitor does not examine how a submission was corrupted; it examines the model that the fusion would serve. That property is what makes it complementary to \eqref{eq:tau} rather than redundant with it: displacement is informative when the submission moves abnormally, while the watchdog covers the evaluated cases in which harmful behavior remains inside the displacement envelope. The tolerance is selected once from clean trusted traffic ($\epsilon=0.02$, i.e., a $2\%$ loss-increase allowance; Section~\ref{sec:gate}) and, as Section~\ref{sec:experiments} shows, is insensitive across the tested range in our evaluation.

The watchdog's guarantee is explicit about its condition, which we state as a proposition:

\begin{proposition}[Watchdog blind spot]
\label{prop:blindspot}
For every set of submitted states $S$ (whether honest, arbitrary, or adversarially chosen) whose fusion satisfies $\mathcal{L}(\hat W_{\text{cand}}(S);\mathcal{D}_{\text{val}}) \le (1+\epsilon)\,\mathcal{L}(\hat W_{\text{ref}};\mathcal{D}_{\text{val}})$, the watchdog passes the round, regardless of its effect on any region of the input distribution that $\mathcal{D}_{\text{val}}$ does not represent. The monitor therefore guarantees integrity \emph{relative to the validation coverage}, not in the absolute; no choice of $\epsilon$ removes this boundary, and Section~\ref{sec:error} quantifies it empirically through a direct validation-set evasion attack.
\end{proposition}

Proposition~\ref{prop:blindspot} is deliberately negative: it fixes the boundary of what the second signal can certify and explains why the evaluation in Section~\ref{sec:error} treats validation coverage as a measurable quantity rather than an assumption. Its empirical form is the direct validation-set evasion attack: detected in $48/60$, $60/60$ and $7/60$ rounds on California, Adult and Communities respectively (Section~\ref{sec:error}).

\subsection{Response}
\label{sec:response}

An alarm matters only if it changes what is served. Throughout, we call the functional knowledge-integrity check the \emph{watchdog}; it evaluates the candidate fused model on $\mathcal{D}_{\mathrm{val}}$ and compares its loss with the anchored reference. We consider three responses to a per-client flag---revert the client to its trusted anchor, exclude it and renormalize the surviving weight columns, or retain the submission and take no action---and adopt reverting. Reverting retains the client's information through a valid historical model; excluding removes a client outright and degenerates the fusion to a reweighted subset. Both are preferable to retaining, which represents a detector whose alarm is logged but not acted upon. When the watchdog \eqref{eq:watchdog} fires, the response is global rather than per-client, because the monitor's signal does not localize to any one client: the whole fusion rolls back to the last accepted fused model.

The two responses are ordered, not concurrent, and the order matters when both trigger in the same round. Per-client remediation runs first: the displacement screen and CUSUM are evaluated against the anchor, flagged clients are reverted to $\bar W^{(k)}$, and the candidate fusion $\hat W_{\text{cand}}$ is formed from the surviving states. The watchdog is then evaluated on that candidate. If it fires, the global rollback supersedes the per-client decisions entirely---every client, including the ones the first screen had accepted, contributes through $\hat W_{\text{ref}}$ rather than through its own submission. A round is therefore either locally repaired or globally rolled back, never both. A client that was reverted is not treated as having accepted its new submission, so its new distance is not appended to $\mathcal{H}_k$; histories are updated only for submissions actually accepted after all checks.

\subsection{The Deployed Procedure}
\label{sec:procedure}

Algorithm~1 states the procedure end to end. Calibration runs once, before any round; the loop then runs once per round and touches only the three checks described above.

\begin{figure}[!t]
\footnotesize
\rule{\columnwidth}{0.5pt}\par\vspace{1pt}
\noindent\textbf{Algorithm 1}\quad WeaveFuse
\vspace{1pt}\par\rule{\columnwidth}{0.5pt}
\begin{algorithmic}[1]
\footnotesize
\STATE \textbf{Input:} trusted-round states $\{W^{(k)}\}_{k=1}^{K}$; calibration data $\mathcal{D}_{\text{cal}}$; validation data $\mathcal{D}_{\text{val}}$; data shares $\pi_k$; multiplier $\alpha$; floor $\tau_{\min}$; tolerance $\epsilon$.
\STATE \textbf{Output:} frozen matrix $A$; per-round decision $\in\{\text{accept},\text{revert},\text{rollback}\}$.
\STATE \textbf{Calibration (once):}
\STATE \quad initialize $z \leftarrow 0$ so that $A_{k,j}=\pi_k$ \quad{\scriptsize\textit{Eq.~\eqref{eq:softmax} at zero}}
\STATE \quad minimize $\mathcal{L}(\hat W(z);\mathcal{D}_{\text{cal}})$ over $z$ \quad{\scriptsize\textit{WeaveFuse objective, Eq.~\eqref{eq:objective}}}
\STATE \quad freeze $A$ from the fitted $z$ \quad{\scriptsize\textit{reused without recalibration}}
\STATE \quad set $\bar W^{(k)}\leftarrow W^{(k)}$ for all $k$ \quad{\scriptsize\textit{anchor at the trusted round}}
\STATE \textbf{For each round $t=1,2,\dots$:}
\STATE \quad receive $\{W^{(k)}\}_{k=1}^{K}$; compute $\hat W\leftarrow\sum_k A_k\odot W^{(k)}$ \quad{\scriptsize\textit{Eq.~\eqref{eq:fusion}}}
\STATE \quad for each $k$: compute $\delta_k$ and $\tau_k$; if $\delta_k>\tau_k$ or CUSUM alarms \quad{\scriptsize\textit{Eqs.~\eqref{eq:tau}, \eqref{eq:cusum}}}
\STATE \qquad revert $k$ to $\bar W^{(k)}$ \quad{\scriptsize\textit{response: revert}}
\STATE \quad recompute $\hat W_{\text{cand}}$ from the surviving states
\STATE \quad if $\mathcal{L}(\hat W_{\text{cand}};\mathcal{D}_{\text{val}})>(1+\epsilon)\mathcal{L}(\hat W_{\text{ref}};\mathcal{D}_{\text{val}})$ \quad{\scriptsize\textit{Eq.~\eqref{eq:watchdog}}}
\STATE \qquad revert the whole fusion to $\hat W_{\text{ref}}$; serve $\hat W_{\text{ref}}$ \quad{\scriptsize\textit{global rollback}}
\STATE \quad else accept $\hat W_{\text{cand}}$, set $\hat W_{\text{ref}}\leftarrow\hat W_{\text{cand}}$, serve $\hat W_{\text{cand}}$
\STATE \quad append accepted $\delta_k$ to $\mathcal{H}_k$; reset $S_k\leftarrow 0$ for accepted clients \quad{\scriptsize\textit{$\bar W^{(k)}$ is \emph{not} updated: anchored, not rolling}}
\end{algorithmic}
\vspace{1pt}\par\rule{\columnwidth}{0.5pt}
\end{figure}

\subsection{Cost}
\label{sec:cost}

Calibration is the only step that touches data and it runs once, over $Kd$ parameters. Every subsequent round costs one element-wise pass over $Kd$---the same order as proportional averaging---plus two forward passes over the validation split for \eqref{eq:watchdog}. The matrix occupies $4Kd$ bytes, i.e. $O(Kd)$ storage---negligible for the scalar and layer-wise rules and modest for the per-coordinate rule at the budgets studied here. Section~\ref{sec:experiments} reports the measured cost and shows that serving a fused model is several times cheaper than serving the equivalent prediction ensemble.

%% file: sections/05_experiments.tex
\section{Experiments and Evaluation}
\label{sec:experiments}

This section asks three questions in order: does the per-coordinate rule beat existing fusion rules (Section~\ref{sec:comparison}), where does the gain come from (Section~\ref{sec:ablation}), and does the two-signal monitor hold under attack (Sections~\ref{sec:security}--\ref{sec:responseexp})? It closes with cost, boundaries and error analysis.

\subsection{Datasets and Settings}
\label{sec:datasets}

We use three attribute-skewed benchmarks, differing in task, size, and---most importantly for this paper---in how unevenly the clients' attributes are distributed. Table~\ref{tab:data} summarises them.

\input{tables/table_1}

California Housing \cite{r72} is partitioned by geographic quadrant, giving four clients of nearly equal size ($24.1$--$25.8\%$ of the pool each). Communities and Crime \cite{r75} is partitioned by US Census region, which is uneven ($15.0$--$32.8\%$). Adult \cite{r76,r77} is partitioned by age band, which is the most uneven of the three ($8.4$--$38.3\%$). This spread is deliberate: as Section~\ref{sec:error} shows, it is what determines how much a per-coordinate rule can gain, and how much damage a compromised client can do.

\paragraph{Splits} Each dataset is partitioned once with a fixed seed into six disjoint sets: a client pool ($65\%$), a validation split ($10\%$), three update batches ($5\%$ each), and a held-out test set ($10\%$). Preprocessing---imputation, standardization and the regression target transform---is fitted on the pool only, so no test statistic leaks into training. The test set is excluded from all training, calibration and checkpoint selection; the validation split is used for calibration early stopping, for the watchdog of~\eqref{eq:watchdog}, and for gate monitoring. This reuse could make the watchdog optimistic, because the same split also selects the calibrated matrix. We test this directly by halving the split: one half calibrates the early-stopping checkpoint, and a \emph{disjoint} half drives the watchdog. The label-inversion experiment then gives the same detection as the shared split on all three datasets ($100\%$, $100\%$, $90\%$), with $0/9$ clean false alarms either way. The reuse therefore does not inflate the watchdog in our evaluation, and Section~\ref{sec:discussion} treats validation-set representativeness as a deployment assumption.

\paragraph{Update quotas} The ratio allocation asks the largest-share client to supply $40\%$ of a batch while it holds only about a quarter of the data. We therefore cap the per-round quota so that both allocation schemes draw the same total volume, and report the realized volumes rather than the nominal $5\%$.

\paragraph{Settings} All models are two-hidden-layer MLPs implemented in PyTorch \cite{r78}. The hidden width is solved so that the parameter count hits each budget ($20{,}000$ / $100{,}000$ / $300{,}000$) as closely as possible, giving realized counts of $20{,}178$--$20{,}277$, $100{,}101$--$100{,}284$ and $300{,}247$--$301{,}074$. Local training runs 30 epochs of AdamW \cite{r64}, with learning rate $10^{-3}$, weight decay $10^{-4}$, dropout \cite{r65} $0.2$ and batch size $256$. Preprocessing and metrics follow standard practice via scikit-learn \cite{r79}, and the evaluation protocol follows recent federated-learning evaluation studies \cite{r80}. Calibration runs at most 500 AdamW steps with patience 100, evaluating every 10 steps; the same budget, optimizer and patience are used for every learned baseline, so no method is advantaged by a larger search. Each configuration is repeated over three seeds (2026, 2027, 2028). The main matrix is run on three independent data partitions (three partition seeds) and both allocation schemes; every experiment runs on a single NVIDIA GeForce RTX 4090.

\subsection{Metrics}
\label{sec:metrics}

For regression we report the root mean squared error in the target's original units,
\begin{equation}
\mathrm{RMSE} = \sqrt{\frac{1}{n}\sum_{i=1}^{n}\left(\hat y_i - y_i\right)^2},
\end{equation}
and for classification the accuracy,
\begin{equation}
\mathrm{Acc} = \frac{1}{n}\sum_{i=1}^{n}\mathbf{1}\!\left[\arg\max_{c}\,\hat p_{i,c} = y_i\right].
\end{equation}
Lower is better for RMSE, higher for accuracy. To compare across methods with different scales we report the relative reduction against a reference $b$,
\begin{equation}
\Delta =
\begin{cases}
\dfrac{b - m}{b}, & \text{regression},\\[2pt]
m - b, & \text{classification},
\end{cases}
\label{eq:delta}
\end{equation}
where $m$ is the method's metric and the second case is in percentage points; $\Delta>0$ always means the method is better. For a set of paired cells we report wins, ties and losses, together with Cliff's $\delta$ computed from the per-cell differences, with the sign fixed so that positive favors our rule. Detection and damage in Section~\ref{sec:security} are defined there, because their definitions depend on the attack.

\subsection{Comparison Results}
\label{sec:comparison}

Table~\ref{tab:main} reports the headline configuration ($100$K budget, equal allocation, final update round, original data partition) and the mean over all 24 configurations per dataset; the complete per-configuration matrix is in Appendix~\ref{app:full}. Table~\ref{tab:win} aggregates over all 216 cells of the original partition. Cells within a dataset share a partition and successive update rounds share model states, so this per-cell count is a descriptive summary; the conservative, independent-unit reading is the partition-level pooling reported next, which preserves the ordering ($24/24$). The $15$ losses are all confined to the two lowest-diversity benchmarks, with a maximum deficit of $0.24\%$ relative RMSE or $0.18$ accuracy points (Section~\ref{sec:error}). To check that the ordering is not an artifact of one split, we repeated the $100$K matrix on two further data partitions and under both allocation schemes; the pooled picture is given below.

\input{tables/table_2}
\input{tables/table_3}

\textbf{The headline numbers.} On California Housing the rule reaches $0.6394$ against $0.7696$ for proportional averaging, $0.7691$ for FedFisher and $0.8797$ for TIES---a $16.92\%$ reduction against proportional averaging. The strongest external baseline is Auto-FedAvg, the learned per-layer rule, at $0.6819$; the margin over it is $6.23\%$. On Communities and Crime the ordering is preserved but compressed ($0.1530$ against $0.1553$ and $0.1551$), and on Adult the rule reaches $0.8530$ accuracy against $0.8474$ for proportional averaging and $0.8491$ for Auto-FedAvg. Averaged over all 24 configurations the gap widens slightly on California ($0.6356$ against $0.7777$) and narrows on Adult ($0.8545$ against $0.8484$), where it nevertheless stays positive at every budget.

\textbf{Where the wins occur.} First, the margins are not uniform: relative to proportional averaging the rule gains $18.28\%$ on California but only $1.61\%$ on Communities and $0.61$ points on Adult. Second, Table~\ref{tab:win} shows $199$ wins, $2$ ties and $15$ losses against the strongest external baseline in each cell, an effect size of Cliff's $\delta=+0.85$. A two-sided Wilcoxon signed-rank test on the 216 paired per-cell differences (214 non-zero, 2 ties) gives $W^{+}=22677$, $z\approx12.3$, $p<10^{-20}$, so the win count is not a tie-breaking artifact. These 216 differences are not independent, however, because they share partitions and update histories; the $p$-value is therefore descriptive, and the independent unit for inference is the data partition (three in total), for which the rule wins $24/24$.  Every one of the $54$ initial-stage cells is won, California is won outright, and the update stages still give $145/162$ wins. The few losses are small: at worst $0.18$ percentage points on Adult and $0.24\%$ relative RMSE on Communities. They are confined to the two benchmarks whose clients are least diverse, which is the failure mode predicted by the granularity argument rather than an unexplained collapse.

\textbf{Robustness across partitions and allocations.} Pooling the $100$K matrix over three data partitions and both allocation schemes (72 seed-level cells per dataset-method pair) leaves every aggregated configuration cell---three datasets $\times$ four stages $\times$ two allocations---with WeaveFuse ahead of the strongest external baseline ($24/24$). At the final update round the pooled margins are $17.3\%$ over proportional averaging and $7.2\%$ over Auto-FedAvg on California, $1.1\%$ and $1.8\%$ on Communities, and $+0.51$ and $+0.35$ accuracy points on Adult. The pooled means over all stages are $0.6193$ / $0.1406$ / $0.8519$ for WeaveFuse against $0.7611$ / $0.1423$ / $0.8463$ for proportional averaging, so neither the split nor the allocation drives the ordering.

\textbf{Against dense and distilled baselines.} Table~\ref{tab:dare} compares with DARE, whose drop-and-rescale operation is safe only when parameters carry redundancy, and with a distillation student trained on pooled data. DARE degrades monotonically with the drop rate (Adult $0.8489$ at $p=0.5$ to $0.8470$ at $p=0.9$; California $0.7659$ to $0.7811$), and the spread across its five random masks grows with the drop rate (standard deviation $0.013$ to $0.027$ on California), the signature of discarding signal rather than redundancy. Distillation is the stronger competitor, reaching $0.7471$ on California averaged over the three budgets against $0.6394$ for WeaveFuse at the headline budget, but it replaces the compression problem with a full training pass over pooled data---exactly the cost one-shot fusion avoids.

\input{tables/table_5}

\begin{figure}[!t]
\centering
\includegraphics[width=\columnwidth]{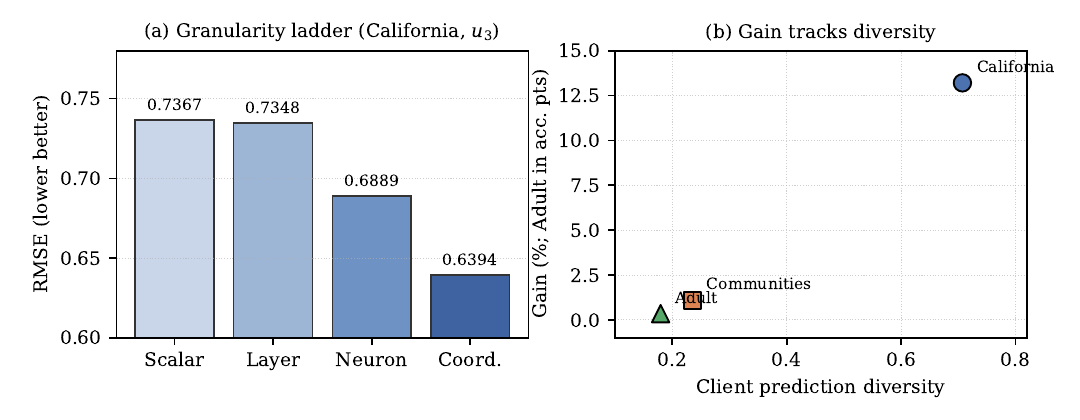}
\caption{Source of the per-coordinate gain. (a) Granularity ladder on California Housing at the final update round. Layer-wise weighting adds little over a scalar rule, while neuron-wise and per-coordinate weights account for the gain. (b) Gain across the three benchmarks versus client prediction diversity; regression gains are relative RMSE reductions and Adult is an accuracy-point gain, with no parameter fitted.}
\label{fig:gain}
\end{figure}

\subsection{Cross-architecture validation}
\label{sec:cifar}
The per-coordinate rule is defined over parameter coordinates and does not depend on the tabular setting, so we test whether its behavior survives a change of architecture and modality. We repeat the granularity ladder on CIFAR-10 with a small CNN ($136{,}874$ parameters) and four clients formed by a Dirichlet$(0.5)$ label-skew partition; everything else follows the tabular protocol (shared initialisation, one calibration at $t=0$, frozen reuse, three seeds, $20$ local epochs). Table~\ref{tab:cifar} reports top-1 accuracy at the final round. The positive result generalizes: the fine-grained rules remain ahead of proportional averaging on every seed, and the neuron-wise step is the single largest gain, exactly as on the tabular ladder. The exact ordering does not: coordinate-wise fails to dominate neuron-wise on two of the three seeds, and on the mean ($0.483$ against $0.503$), so on a convolutional model the output channel---not the individual coordinate---is the level at which the task supervision is best expressed. We report this because it answers where the method applies: the coordinate is the useful unit on MLPs, the neuron (output channel) on CNNs, and in both cases the gain over a single global rule is real. The same run exposes a second boundary: the fixed watchdog tolerance $\epsilon=0.02$ is too tight for this model and produces clean-round alarms in two of six seed-runs, so the tolerance must be retuned when the model or task changes. The tension is quantitative. On this model the benign loss drift across the three rounds is large and variable: the worst clean round reaches a validation-loss ratio of $1.163$ in a confirmation run. Even a tolerance of $0.15$ therefore still fires on clean traffic, and the tolerance that would remove it (above $0.17$) suppresses the weaker attack signals further. At a fixed $0.15$, label-inversion detection falls from $58/60$ to $50/60$, and BadNets detection from $34/60$ to $16/60$. On the CNN, in other words, the clean drift and the weakest attack signals overlap and no single fixed $\epsilon$ separates them. Our rule for a new architecture is therefore to set $\epsilon$ from the clean-round loss-ratio distribution (its upper quantile) and to recalibrate whenever the loss is non-stationary across rounds; where the clean and attacked distributions overlap, the operator must trade sensitivity against the false-alarm rate rather than expect both. The monitor's behavior on \emph{targeted} attacks is unaffected (Section~\ref{sec:discussion}).

\input{tables/table_14}

The same CNN is the subject of the targeted-attack check reported in Table~\ref{tab:badnets} and discussed in Section~\ref{sec:discussion}.

\input{tables/table_16}

\subsection{Ablation and Sensitivity}
\label{sec:ablation}

\textbf{Granularity.} Table~\ref{tab:granularity} isolates what the per-coordinate capacity itself buys, holding supervision, optimizer and freeze policy fixed. On California the sequence falls from scalar $0.7367$ and layer-wise $0.7348$ to neuron-wise $0.6889$ and per-coordinate $0.6394$. Relative to the previous rung, the layer-wise step is worth only $0.26\%$, indistinguishable from a scalar rule, while the neuron-wise step is worth $6.25\%$ and the per-coordinate step a further $7.19\%$. Cumulatively, the three rungs deliver $0.26\%$, $6.49\%$ and $13.21\%$ against the scalar rule. The gain therefore appears only once the rule can address individual neurons (Fig.~\ref{fig:gain}a); this also explains why Auto-FedAvg, which is layer-wise, is the baseline we lead by the smallest margin. Granularity alone is not enough. A passive per-coordinate rule that weights by the empirical Fisher diagonal~\cite{r24} has the same coordinate-level freedom but no task supervision, and it reaches only $0.7691$ RMSE on California against $0.6394$ for WeaveFuse, $0.1564$ against $0.1530$ on Communities, and $0.8496$ against $0.8530$ accuracy on Adult (Table~\ref{tab:main}). Both axes therefore matter: granularity decides where the rule \emph{can} act, and task supervision decides how it is fitted.

\input{tables/table_4}

\textbf{The prior is only a warm start.} The no-prior variant ($0.6394$) and the random-initialization variant ($0.6394$) are identical to the full variant on California, so the sample-size prior contributes nothing beyond a good starting point. The recalibrated variant, which relearns the matrix every round, reaches $0.5959$ at the final round---but at the initial stage the two are identical by construction ($0.5979$ each)---so freezing costs $6.8\%$ only after the data distribution has moved.

\textbf{Client diversity predicts the gain.} The three benchmarks order exactly by client prediction diversity: $0.7072$ (California), $0.2352$ (Communities), $0.1797$ (Adult), against granularity gains of $13.21\%$, $1.09\%$ and $0.35$ points. The relation is not a coincidence (Fig.~\ref{fig:gain}b): a scalar rule already captures clients that are uniformly better or worse, so the remaining gain comes from coordinate-level structure, which is what this diversity measures.

\begin{figure}[!t]
\centering
\includegraphics[width=\textwidth]{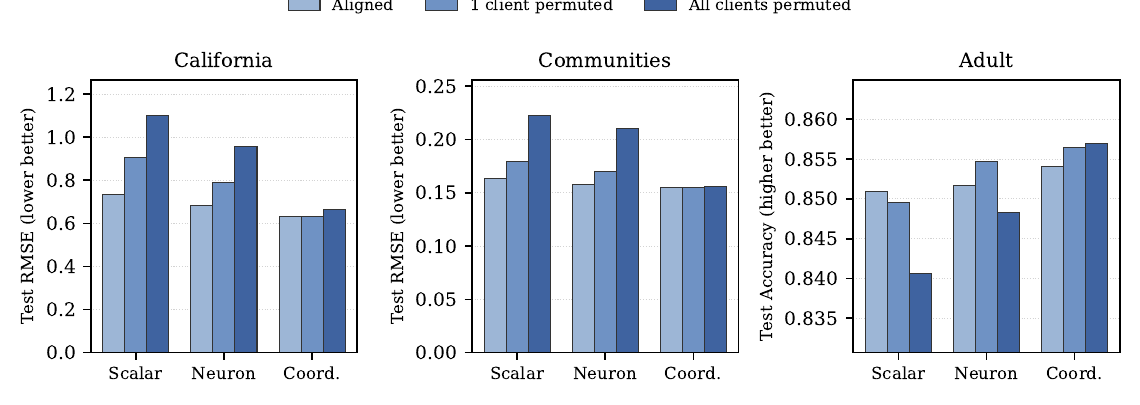}
\caption{Permutation alignment. Permuting the hidden units of the client MLPs preserves each client's function but breaks the shared coordinate layout. Scalar and neuron-wise fusion degrade sharply, while the per-coordinate rule is almost unaffected, so its gain does not depend on clients sharing a coordinate system. Table~\ref{tab:perm} gives the numbers.}
\label{fig:perm}
\end{figure}

\textbf{The coordinate rule does not need a shared coordinate system.} The per-coordinate rule compares coordinate $j$ of one client with coordinate $j$ of another. Our clients start from the same initialisation, so this correspondence holds by construction, and it is fair to ask whether the gain comes from the fusion rule or only from that shared start. We test this directly by permuting the hidden units of the client MLPs. The permutation is an exact symmetry: each client still computes exactly the same function ($\max|\Delta f|<10^{-4}$), only its coordinates are in a different order. Table~\ref{tab:perm} and Fig.~\ref{fig:perm} report the final-stage metric when one client, or every client independently, is permuted. The coarse rules break under misalignment: with all clients permuted, scalar averaging loses $49\%$ on California and $36\%$ on Communities, and neuron-wise fusion $40\%$ and $33\%$. The per-coordinate rule is almost unchanged ($+5\%$ on California, $0\%$ on Communities, and no loss on Adult), and the ordering repeats on every seed. The reason is that the coordinate coefficients are re-fitted to the coordinates that actually arrive, so the rule can route around a permuted client; a scalar or neuron-level rule has too few degrees of freedom to do the same. Practically, WeaveFuse therefore does not rely on clients sharing a coordinate system. It also means that $A_{k,j}$ is best read as a coordinate-wise fusion coefficient over each submission's own layout, rather than as a fixed semantic unit---the point we flagged in Section~\ref{sec:method}.

\input{tables/table_18}

\textbf{The budget interacts with the supervision, not with the capacity.} This is where the two objectives diverge sharply. Under parameter-space supervision the budget is almost irrelevant: the three budgets give results identical to six decimal places on California and Communities (range $0.000000$), because that objective early-stops at step 10---the distance to the centralized reference saturates immediately. Under task-loss supervision the budget matters on California (range $0.095110$: $0.7005$ at 100 steps to $0.6054$ at 500) and much less on Communities ($0.002186$) and Adult ($0.005255$). The flatness of the parameter-space sweep is thus evidence \emph{against} that objective rather than for a smaller budget.

\textbf{A loss-CUSUM extension is indistinguishable in this setting.} We also evaluated a variant that adds a CUSUM statistic over validation loss to the watchdog. Across all $594$ paired configurations of the tolerance sweep the two variants fire on exactly the same rounds and produce identical test metrics, so the additional signal contributes nothing here; we report the watchdog alone in the main results and keep the variant as an implementation option.

\textbf{The gate threshold is insensitive in the tested range.} Across five multipliers spanning $1.5$ to $8.0$, clean-round false alarms stay at zero: no clean round exceeds a validation-loss ratio of $1.0182$, below even the tightest $2\%$ tolerance (Table~\ref{tab:gate}). The threshold does affect how much damage the displacement rule tolerates---at $0.3\tau$ the worst-case RMSE on California rises from $0.7165$ at a multiplier of $1.5$ to $28.2529$ at $8.0$ (Table~\ref{tab:gate}, bottom block)---but the watchdog holds it between $0.6477$ and $0.6581$ across the entire range.

\subsection{Robustness of Calibration and Scale}
\label{sec:robustness}

\textbf{The calibration pool can shrink $100\times$.} Table~\ref{tab:budget} shrinks the trusted pool from its full size to $1\%$ while keeping everything else fixed. On California the rule degrades gracefully from $0.6391$ to $0.6641$---a $3.9\%$ relative loss for a $100\times$ smaller pool---and still leads proportional averaging by $13.7\%$ at $1\%$. On Communities and Adult the metric moves by less than half a point across the entire range, and on Adult the rule stays ahead of proportional averaging at every budget. The practical reading is that the matrix does not need a large trusted pool: what it needs is a representative one.

\input{tables/table_9}

\textbf{FedDF-style distillation stays behind.} A two-model ensemble-distillation baseline in the FedDF style---plain and with BN correction---is trained on pooled data under the same budget. It never approaches either WeaveFuse or proportional averaging on California ($1.26$--$1.28$ RMSE against $0.6391$), trails on Communities ($0.179$ against $0.1530$), and reaches only $0.829$ accuracy on Adult against $0.8530$. Without BN statistics from each client's activations, ensemble distillation does not transfer to these MLPs; adding BN correction does not close the gap.

\textbf{One-shot baselines and test-time merging stay behind.} Table~\ref{tab:oneshot} adds a greedy FuseFL selection and a dense-consensus ensemble, plus AdaMerging as a layer-wise test-time merging rule. FuseFL is the stronger one-shot competitor but trails WeaveFuse on every dataset at both stages (California $0.7239$ against $0.6391$ at the final round); dense consensus is within noise of proportional averaging; AdaMerging improves on proportional averaging on California ($0.7800$) but remains $22\%$ behind the per-coordinate rule. A related-work note covers data-free DENSE and progressive FedLPA. DENSE distills from an ensemble without server data, which cannot produce the per-coordinate matrix this paper studies; FedLPA aggregates layer-wise posteriors rather than fusing parameters. Neither is directly comparable without changing the method's object, so we compare against the two closest implementable one-shot rules and the layer-wise test-time merger.

\input{tables/table_10}

\textbf{The granularity ladder survives scale.} At $K{=}10$ and $K{=}20$ the ladder keeps its order on every dataset (Table~\ref{tab:granK}): layer-wise remains within $1\%$ of scalar, neuron-wise recovers most of the intermediate gap, and the per-coordinate rule stays best on all three benchmarks. The margins narrow with $K$---California's coordinate advantage over the scalar rule falls from $13.2\%$ at $K{=}4$ to $11.7\%$ at $K{=}20$---but the direction is unchanged, so the gain degrades predictably rather than disappearing.

\textbf{The gain persists as the federation grows.} Table~\ref{tab:kclients} scales the federation from four to twenty clients by drawing additional clients from the same pool. WeaveFuse remains the best method at every $K$ on every dataset. The margins narrow on California as $K$ grows ($16.9\%$ at $K{=}4$, $14.8\%$ at $K{=}20$, both relative to proportional averaging), because with more clients the average client share---and hence the heterogeneity any single client contributes---shrinks. On Communities and Adult the absolute margins widen instead ($0.1553\!\to\!0.1684$ RMSE and $0.8474\!\to\!0.8377$ accuracy for proportional averaging), so the rule loses least from dilution.

\input{tables/table_11}
\subsection{Security Evaluation}
\label{sec:security}

\paragraph{Definitions} A submission is \emph{detected} if at least one adversarial client is flagged before fusion, and \emph{fully detected} if every adversarial client is. The \emph{damage} of a round is the fused model's test metric expressed relative to the clean fused model. A \emph{false alarm} is a flag on a round with no adversary present. Each attack is run with every single-client set ($25\%$ of clients) and every two-client set ($50\%$), ten attacked subsets plus a clean baseline.

\begin{figure}[!t]
\centering
\includegraphics[width=\columnwidth]{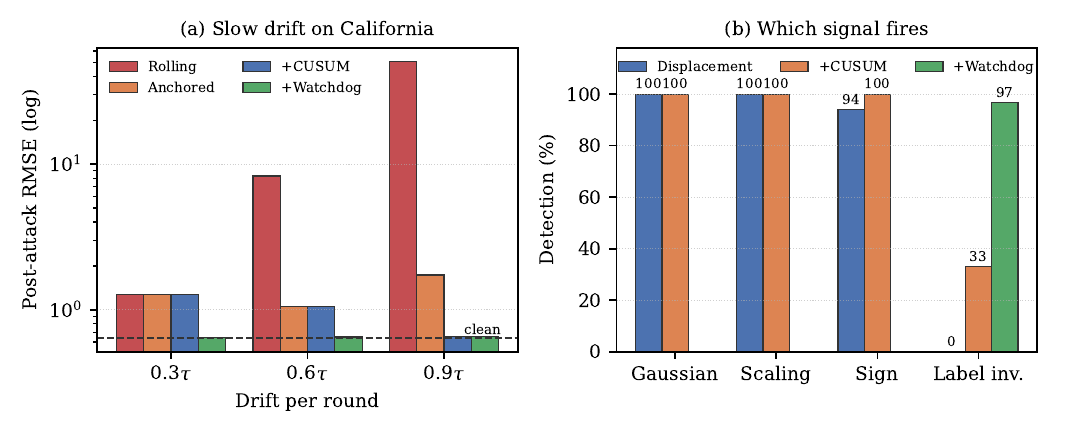}
\caption{Displacement and consequence as distinct signals. (a) Slow drift on California Housing at three strengths (the same grid as Table~\ref{tab:gate}): a rolling reference admits accumulating damage, anchoring and CUSUM improve the displacement signal, and the watchdog keeps all evaluated strengths near the clean value. (b) Detection by attack family and policy; label inversion is missed by displacement alone and detected only when the candidate fused model is scored. The panel illustrates the mechanism; the tabulated numbers are in Table~\ref{tab:gate}.}
\label{fig:gate}
\end{figure}

\paragraph{Attack evaluation across rounds} Table~\ref{tab:attacks} reports detection under the deployed design. Gaussian noise and parameter scaling displace a submission far beyond its own trajectory and are caught in $100\%$ of rounds by any policy. Sign flipping is caught in $94\%$ of rounds by displacement alone and in $100\%$ once CUSUM accumulates round-over-round growth, because a flipped head displaces parameters by less than the per-client threshold on Adult. Label inversion is the informative case: it retrains the client on inverted targets, so the submission moves by an amount indistinguishable from an honest update. Displacement screening never detects it. CUSUM reaches $33\%$ because some label-inversion runs produce small positive displacement growth across arrivals even though no single submission crosses its threshold; this is partial accumulation, not a reliable displacement signature. The two-signal deployed monitor raises detection to $96.7\%$ overall ($87/90$; Clopper--Pearson $95\%$ CI $[90.6,99.3]\%$), with $100\%$ on both regression benchmarks ($30/30$ each; CI $[88.4,100]\%$) and $90\%$ on Adult ($27/30$; CI $[73.5,97.9]\%$). Clean-round false alarms are zero ($0/72$; Clopper--Pearson upper bound $5.0\%$), and the watchdog itself never fires on clean traffic (Fig.~\ref{fig:gate}b).

\textbf{Robust aggregation and the evaluated attacks.} Classical robust aggregators---coordinate-wise median, trimmed mean and Krum---are not run as separate baselines here, because they are parameter-space rules of the same family as our displacement screen. They compare submitted coordinates and reject points that lie far from the bulk, so on the parameter-moving attacks of Table~\ref{tab:attacks} (Gaussian noise, scaling, sign flip) their expected behaviour matches the displacement screen, and they are blind to label inversion for the same reason: an inverted retrain produces a submission that is an ordinary-looking point in parameter space, leaving no large coordinate displacement for a median or a distance filter to reject. This is precisely the gap that the consequence signal closes, and it is why the comparison we pursue is between signals rather than between robust estimators.

\input{tables/table_6a}

\paragraph{Slow drift} A more demanding adversary moves by a small fraction of the threshold per round, so that each step looks benign while the accumulation does not. Table~\ref{tab:gate} reports the outcome on California Housing, whose clean fused model scores $0.6394$. The rolling reference---replaced on acceptance---detects nothing at any strength, because each accepted step silently becomes the new baseline; the damage it admits grows from $1.2784$ at $0.3\tau$ to $8.2955$ at $0.6\tau$ and $50.6696$ at $0.9\tau$. Anchoring the reference fixes the strong-drift regime but leaves the weakest exposed ($0\%$ detection at $0.3\tau$). CUSUM raises detection to $50\%$ at $0.6\tau$ and $100\%$ at $0.9\tau$ but still sees nothing at $0.3\tau$. The watchdog restores the clean value at every strength ($0.6477$, $0.6500$, $0.6581$) with $75\%$, $97\%$ and $100\%$ detection (Fig.~\ref{fig:gate}a). Across all thirty-six drift configurations the relation between detection and damage is sharp: where detection is zero the median damage is $22.3\%$ of clean and the worst case is $78\times$; above $90\%$ detection the median damage is $1.1\%$ and the worst case $3.1\%$.

\input{tables/table_6b}

\begin{figure}[!htbp]
\centering
\includegraphics[width=\textwidth]{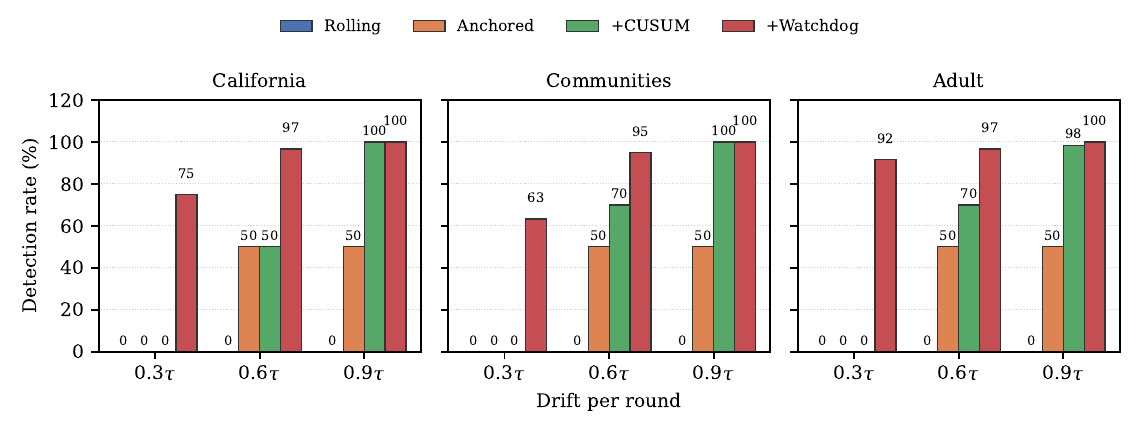}
\caption{Drift robustness across the three benchmarks at the default threshold multiplier. Detection rate versus drift strength for the rolling, anchored, anchored$+$CUSUM and anchored$+$CUSUM$+$watchdog policies. A rolling reference detects nothing; anchoring fixes the strong-drift regime but leaves the weakest exposed; CUSUM recovers the middle strengths; the watchdog restores high detection at every strength. Clean-round false alarms are zero throughout. Damage over the full drift-strength $\times$ threshold-multiplier grid is tabulated in Table~\ref{tab:gate}.}
\label{fig:heat}
\end{figure}

\input{tables/table_7b}
\paragraph{Bounded noise: a displacement attack that is harmless} A complementary question is whether the displacement screen ever misses something that matters. Bounded noise is drawn inside the client's own displacement envelope at $1.0$, $0.7$ and $0.5$ of the threshold. It is never flagged ($0$ detections over the $1{,}080$ rounds that carry the perturbation, and none across the full $2{,}160$-round sweep), yet the damage it causes is negligible. The worst case on California is $0.6539$ RMSE against a clean $0.6391$ ($2.3\%$), and on Communities and Adult the metric is statistically unchanged from clean ($0.1530$ and $0.8536$ against $0.1530$ and $0.8530$). This is the expected behavior of a random-direction perturbation inside the envelope and delimits the screen's blind spot: an in-envelope random attack is not dangerous enough to require detection.

\paragraph{Twelve-round staircase} Table~\ref{tab:st12} extends the drift study to twelve rounds of a staircase adversary that adds $f=0.9$ of the threshold per round with two compromised clients, under both allocations. The rolling reference fails outright: each accepted step becomes the new baseline, the fused model diverges on both regression benchmarks (metric overflow by round 2--3), and Adult falls from $0.8543$ to $0.7452$. The anchored policy holds the final metric at $0.6413$ / $0.1532$ / $0.8543$ (equal allocation), statistically indistinguishable from the clean value, with or without the watchdog. The twelve-round result therefore completes the drift picture of Table~\ref{tab:gate}: anchoring is what stops the accumulation, and the watchdog is what covers the weakest, individually-invisible steps.

\input{tables/table_12}

\subsection{Adaptive Attacks}
\label{sec:adaptive}

The attacks so far are fixed corruptions. A stronger adversary optimizes its submission against the public detectors. Because $\tau_k$ and the CUSUM allowance are public, it can search for the admissible submission that does the most damage to the fused model, using its own local rows as a proxy for the validation distribution, without querying the watchdog. We instantiate two such attacks: a projected gradient ascent inside the displacement envelope (PGD) and a multi-round drift that moves along the direction of steepest fused-loss growth. By construction the displacement screen and the CUSUM see nothing, so the only signal that can react is the watchdog.

Table~\ref{tab:adaptive} reports the outcome. When the watchdog is disabled, both attacks evade the displacement screen and the CUSUM in every one of the sixty attacked rounds, and the damage is severe. The worst California RMSE is $211.9$ against a clean $0.642$, Communities reaches $3.54$ against $0.155$, and Adult falls to $0.235$ accuracy against $0.854$. This is the empirical form of the blind spot the method predicts---a submission can satisfy every public displacement constraint and still describe an arbitrarily harmful fused model. Adding the watchdog changes the picture completely: it fires in all sixty rounds ($60/60$; Clopper--Pearson $95\%$ CI $[94.0,100]\%$) and rolls the fusion back to the anchor, restoring the clean level ($0.648$, $0.158$, $0.854$). A control that runs the identical attack against proportional averaging under the identical gate shows the same behavior: it evades both screens at $0/60$ and is detected by the watchdog at $60/60$. The adaptive surface therefore comes from the gate design rather than from the learned per-coordinate matrix; the matrix neither widens nor narrows it. Clean-round false alarms remain at zero.

The construction is honest about its assumption: the adversary optimizes on its own rows, not on the server's validation set, and the watchdog succeeds precisely because that proxy does not match the validation distribution. An adversary that could query the watchdog, or that knew the validation support exactly, would be a different and stronger threat; we return to this in Section~\ref{sec:discussion}.

A further control hands the PGD adversary the server validation split itself as substitute data, the strongest in-model proxy, relaxing the stated threat model. Detection is unchanged: $180/180$ under the deployed design, versus $180/180$ with the local-row proxy (Table~\ref{tab:proxyctrl}). The perfect rate is therefore not an artifact of proxy mismatch.

\input{tables/table_15}

\input{tables/table_13}

\textbf{Which signal to trust.} Table~\ref{tab:whichscreen} reads the same results by signal rather than by attack family. It shows that the useful signal depends on what the attack changes. Families whose submissions land far from their own trajectories---Gaussian noise, parameter scaling, sign flip---are handled by displacement and CUSUM in our evaluation. Families that keep the displacement inside the envelope---label inversion and the weakest slow drift---require scoring the fused model. This is an empirical statement about the attacks we evaluate; an adaptive attacker could still target validation regions that are uncovered, as discussed in Section~\ref{sec:discussion}. Within the evaluated threat model, however, the two monitors expose different failure modes rather than serving as two tunings of the same threshold.

\subsection{Detection Is Not Response}
\label{sec:responseexp}

A detector changes deployment only if its alarm changes the served model, so Table~\ref{tab:remediation} separates detection from response: the first three columns share the same detection rule and differ only in what happens to a flagged client, and the fourth adds the watchdog. Each entry is the worst metric over three seeds and all ten attacked client sets.

\input{tables/table_8}

\textbf{Retaining flagged submissions is unsafe.} Retaining a flagged submission takes California Housing from a clean $0.6382$ to $142{,}436.2$ under parameter scaling---an error amplification of $2.2\times10^{5}$-fold (a relative damage of $2.2\times10^{7}\%$)---and takes Adult from $0.8545$ accuracy to $0.2712$ under Gaussian noise, close to chance.

\textbf{Label inversion is invisible to every displacement-based response.} On California and Adult the revert and exclude columns give \emph{exactly} the alarm-only number for label inversion ($1.2473$ and $0.1470$). This is not an oversight but the definition of the attack: its displacement stays inside the envelope, no client is ever flagged, and no per-client response can fire. Only the watchdog recovers the clean value ($0.6477$ on California, $0.8506$ on Adult).

\textbf{Reverting beats excluding.} On California, reverting recovers $0.6581$ whereas excluding the flagged client and re-normalizing recovers only $0.8255$, a $25.4\%$ difference, because reverting keeps the client's information through a valid historical model while excluding degenerates the fusion to a reweighted subset. The same effect appears in isolation when a client is simply absent: dropping one costs $0.5$--$8.1\%$ on California, depending on which client.

\textbf{Capacity-weighted risk.} The worst-case column hides a strong regularity. Under label inversion the post-attack metric is an almost perfectly monotone function of the share of pool rows held by the compromised clients: the correlation is $+0.991$ on California, $+0.993$ on Communities and $-0.940$ on Adult, where the sign flips because that metric is accuracy. The mechanism is that the fusion matrix starts at the sample-proportion prior $\pi_k$ and stays correlated with it after calibration, so the attacker's aggregate fusion weight is close to its data share. The effect is visible only where client sizes are uneven: on Adult, compromising the two largest clients ($67.9\%$ of the data) leaves $0.1511$ accuracy while compromising the two smallest ($32.1\%$) leaves $0.8332$. On California, where every client holds about a quarter of the rows, the spread across subsets is $0.26$ RMSE; on Adult it is $0.70$ accuracy. On Adult we observe that a compromised share below roughly one third leaves accuracy above $0.83$ and a share above roughly $45\%$ leaves it near $0.51$; we report this as an empirical range observed on that benchmark, not as a universal constant.

\textbf{Worst-case summaries hide the spread.} Because the damage is so uneven across subsets, a single worst-case number misrepresents the typical outcome. On Adult under label inversion the alarm-only response has a worst case of $0.1470$ but a median of $0.5657$ and a best case of $0.8534$; with the watchdog the three statistics are $0.8506$, $0.8536$ and $0.8561$. We report all three wherever the spread is large.

\paragraph{Case study: two compromised subsets on Adult} The aggregate relation is easiest to see in two Adult subsets. Inverting the labels of the two largest Adult clients ($67.9\%$ of the pool) leaves the fused model at $0.1511$ accuracy, against a clean $0.8545$; no client is flagged in either the revert or the alarm-only configuration, so the identical number appears in both columns. Inverting the single smallest client ($8.4\%$) leaves $0.8517$, a loss of $0.28$ points. The same attack, the same rule, and the same number of rounds therefore produce accuracies that differ by a factor of $5.6$ ($0.8517$ against $0.1511$), or equivalently a loss of $0.0028$ against one of $0.7034$, purely because of how much data the compromised clients hold. The watchdog collapses the difference: both subsets end at $0.8543$ and $0.8517$ respectively, within $0.3$ points of the clean model. This is the practical argument for monitoring consequence rather than trusting the outcome to the size distribution---an adversary who happens to control the larger clients is exactly the one whom per-client screening cannot see.

\subsection{Long-Horizon Reuse, Cost, and Boundaries}
\label{sec:costexp}

\input{tables/table_7}

The deployment cost and the twelve-round margin are reported together in Table~\ref{tab:cost}.

\textbf{Freezing does not decay.} One caveat on comparing absolute values across experiments: the twelve-round study uses the full update partitions, whereas Section~\ref{sec:comparison} draws only the per-round quota, so a given round here sees more data than the corresponding stage there. The margin is computed against proportional averaging on the same states, so the comparison within this experiment is unaffected. Over twelve rounds of reuse on California the margin over proportional averaging is $16.73\%$ at round one and $16.73\%$ at round twelve, with no trend in between (the two means differ only in the third decimal place, $16.727\%$ and $16.730\%$, so the match is rounding, not a repeated value); Communities and Crime moves from $1.46\%$ to $1.33\%$ and Adult from $1.15\%$ to $0.55\%$. A single calibration pass therefore amortizes over the deployment.

\textbf{Serving cost.} Measured with 256-sample batches and the host-to-device copy excluded, the fused model runs at $0.147$--$0.196$\,ms per batch against $0.571$--$0.760$\,ms for the four-model ensemble, a factor of $3.7$ to $4.1$. Calibration itself costs $2.4$ seconds once, averaged over budgets and datasets ($374$ AdamW steps). The matrix occupies $4Kd$ bytes: $1.603$\,MB for the per-coordinate rule at the $100$K budget, $0.018$\,MB for the neuron-wise rule, and negligible below that. The neuron-wise rule is thus the practical operating point when storage is constrained, reaching $6.49\%$ of the total gain for $1.1\%$ of the storage---$360\%$ of gain per megabyte against $8.2\%$ for the per-coordinate rule.

\textbf{Partial participation.} When one client is simply absent and the surviving weight columns are re-normalized, California degrades by $0.5\%$ to $8.1\%$ depending on which client is missing, with the two largest clients costing the most. This is the mechanism behind the ranking of responses in Table~\ref{tab:remediation}.

\textbf{Heterogeneous architectures.} With clients of different hidden widths, fusing the raw submissions fails on a shape mismatch; padding every client to a common width makes fusion possible but yields an RMSE of $1.13$--$1.14$ against $0.6394$ for the homogeneous case. We report this as a feasibility result only: an explicit mapping makes one-shot fusion \emph{possible} across architectures, but we do not claim it makes it good.

\subsection{Error Analysis}
\label{sec:error}

\textbf{Where the rule does not win.} Twelve of the fifteen losses sit on Adult, where the margin over Auto-FedAvg is $0.46$ points on average and the largest deficit is $0.10$ points. This is consistent with the diversity ordering: Adult has the lowest client diversity of the three ($0.1797$), so per-coordinate degrees of freedom have little structure to exploit, and a binary decision boundary is already well served by a global reweighting.

\textbf{High-capacity degradation is general.} On California the rule worsens from $0.6148$ at 20K to $0.6844$ at 300K while the centralized reference improves from $0.5408$ to $0.5342$. This is not specific to our rule: proportional averaging degrades from $0.7324$ to $0.8339$ and Auto-FedAvg from $0.6628$ to $0.7254$ over the same range. What differs is the rate---relative to the centralized model our gap widens from $1.14\times$ to $1.28\times$, against $1.35\times$ to $1.56\times$ for proportional averaging---so the degradation is a property of fusing without data rather than a defect of the learned matrix.

\textbf{Non-identifiability.} The fusion matrices are nearly orthogonal across seeds on California (Pearson $0.017$--$0.019$) yet highly consistent on Adult ($0.973$). The magnitude explains why: on California two seeds differ by $0.054$ in weight while the deviation from uniform is only $0.038$, whereas on Adult the deviation is $0.090$ and the seed difference $0.019$. California nonetheless admits many near-equivalent solutions---test RMSE varies by only $0.0064$ across seeds---so the solution is not unique, but the performance is stable.

\FloatBarrier

%% file: tables/table_1.tex
\begin{table}[!htbp]
\centering
\caption{Dataset statistics and the attribute used to partition clients. Features counts the model's input dimension after preprocessing.}
\label{tab:data}

  \scriptsize
  \setlength{\tabcolsep}{2.2pt}
  \renewcommand{\arraystretch}{1.06}

\begin{tabular}{@{}l l r r p{0.95in}@{}}
\toprule
Dataset & Task & Rows & Dim. & Client split \\
\midrule
California & regression & 20{,}640 & 8 & geographic quadrant \\
Communities & regression & 1{,}994 & 122 & US Census region \\
Adult & classification & 48{,}842 & 107 & age band \\
\bottomrule
\end{tabular}
\end{table}

%% file: tables/table_2.tex
\begin{table*}[!htbp]
\centering
\caption{Main results at the headline configuration (100K budget, equal allocation, final update round) and the mean over all 24 configurations (3 budgets $\times$ 2 allocations $\times$ 4 stages). Cells are mean\,$\pm$\,standard deviation over the three seeds. Lower is better for the two regression sets (California, Communities); higher is better for Adult. Method abbreviations: \emph{PSC} = parameter-space calibration (optimises to a centralised reference); \emph{Proportional} = sample-count weighted averaging; \emph{FedFisher} = diagonal-Fisher weighting \cite{r24}; \emph{Auto-FedAvg} = learned per-layer coefficients \cite{r38}; \emph{TIES} = truncate-elect-sign merging; \emph{Ensemble} = four-model prediction ensemble; \emph{Centralized} = single model trained on pooled data (upper bound).}
\label{tab:main}

  \scriptsize
  \setlength{\tabcolsep}{3.0pt}
  \renewcommand{\arraystretch}{1.06}
\resizebox{\textwidth}{!}{%
\begin{tabular}{@{}l rrrrrrrr@{}}
\toprule
 & Task-loss & PSC & Proportional & FedFisher & Auto-FedAvg & TIES & Ensemble & Centralized \\
\midrule
California (100k/equal/u3) & $0.6394\pm0.0064$ & $0.7701\pm0.0149$ & $0.7696\pm0.0148$ & $0.7691\pm0.0147$ & $0.6819\pm0.0134$ & $0.8797\pm0.0458$ & $0.7419\pm0.0276$ & $0.5380\pm0.0033$ \\
California (mean) & $0.6356\pm0.0035$ & $0.7769\pm0.0090$ & $0.7777\pm0.0085$ & $0.7769\pm0.0081$ & $0.6846\pm0.0032$ & $0.8804\pm0.0144$ & $0.7362\pm0.0149$ & $0.5401\pm0.0011$ \\
Communities (100k/equal/u3) & $0.1530\pm0.0001$ & $0.1552\pm0.0010$ & $0.1553\pm0.0009$ & $0.1564\pm0.0006$ & $0.1551\pm0.0010$ & $0.1606\pm0.0018$ & $0.1562\pm0.0009$ & $0.1549\pm0.0017$ \\
Communities (mean) & $0.1543\pm0.0003$ & $0.1568\pm0.0003$ & $0.1568\pm0.0003$ & $0.1580\pm0.0002$ & $0.1575\pm0.0012$ & $0.1639\pm0.0016$ & $0.1573\pm0.0003$ & $0.1548\pm0.0005$ \\
Adult (100k/equal/u3) & $0.8530\pm0.0017$ & $0.8519\pm0.0022$ & $0.8474\pm0.0016$ & $0.8496\pm0.0043$ & $0.8491\pm0.0027$ & $0.8369\pm0.0034$ & $0.8401\pm0.0027$ & $0.8531\pm0.0021$ \\
Adult (mean) & $0.8545\pm0.0004$ & $0.8525\pm0.0012$ & $0.8484\pm0.0011$ & $0.8500\pm0.0011$ & $0.8493\pm0.0012$ & $0.8330\pm0.0050$ & $0.8408\pm0.0014$ & $0.8549\pm0.0004$ \\
\bottomrule
\end{tabular}}
\end{table*}

%% file: tables/table_3.tex
\begin{table}[!htbp]
\centering
\caption{Win rates against the strongest external baseline in each cell. Rows partition the same 216 paired cells by dataset and by stage; the final row compares against the four-model ensemble. Positive Cliff's $\delta$ favours WeaveFuse.}
\label{tab:win}

  \scriptsize
  \setlength{\tabcolsep}{3.0pt}
  \renewcommand{\arraystretch}{1.06}
\begin{tabular}{@{}l c c c c@{}}
\toprule
Slice & Wins & Ties & Losses & Cliff's $\delta$ \\
\midrule
California & 72 & 0 & 0 & $+1.00$ \\
Communities & 69 & 0 & 3 & $+0.92$ \\
Adult & 58 & 2 & 12 & $+0.64$ \\
\midrule
Initial stage & 54 & 0 & 0 & $+1.00$ \\
Updates 1--3 & 145 & 2 & 15 & $+0.80$ \\
\midrule
All cells vs. strongest external & 199 & 2 & 15 & $+0.85$ \\
All cells vs. ensemble & 215 & 0 & 1 & $+0.99$ \\
\bottomrule
\end{tabular}
\end{table}

%% file: tables/table_5.tex
\begin{table}[!htbp]
\centering
\caption{Comparison with DARE and distillation at the 100K budget, equal allocation, final round, three seeds. WeaveFuse uses task-loss calibration. DARE values average five drop masks (the standard deviation across masks is $0.013$ at $p=.5$ and $0.027$ at $p=.9$ on California, growing with the drop rate); distillation is the three-scale mean.}
\label{tab:dare}

  \scriptsize
  \setlength{\tabcolsep}{3.0pt}
  \renewcommand{\arraystretch}{1.06}

\begin{tabular}{@{}l r r r r@{}}
\toprule
Dataset & WeaveFuse & DARE ($p{=}0.5$) & DARE ($p{=}0.9$) & Distillation \\
\midrule
California & 0.6394 & 0.7659 & 0.7811 & 0.7471 \\
Communities & 0.1530 & 0.1566 & 0.1563 & 0.1573 \\
Adult & 0.8530 & 0.8489 & 0.8470 & 0.8439 \\
\bottomrule
\end{tabular}
\end{table}

%% file: tables/table_14.tex
\begin{table}[!htbp]
\centering
\caption{CIFAR-10 cross-architecture check (small CNN, 136{,}874 parameters, four Dirichlet label-skew clients, three seeds, 20 local epochs). Top-1 accuracy at the final round. The fine-grained rules beat proportional averaging, but coordinate-wise does \emph{not} dominate neuron-wise on this benchmark (see text).}
\label{tab:cifar}
  \scriptsize
  \setlength{\tabcolsep}{3.5pt}
  \renewcommand{\arraystretch}{1.06}
\begin{tabular}{@{}l c c c c@{}}
\toprule
Rule & Free params & seed 2026 & seed 2027 & seed 2028 \\
\midrule
Proportional        & 0       & 0.4467 & 0.3691 & 0.4764 \\
Scalar              & 4       & 0.4356 & 0.4106 & 0.5244 \\
Layer-wise          & 16      & 0.4649 & 0.4300 & 0.4975 \\
Neuron-wise         & 976     & \textbf{0.5210} & \textbf{0.4618} & \textbf{0.5267} \\
Coordinate          & 547{,}496 & 0.5477 & 0.4148 & 0.4857 \\
\bottomrule
\end{tabular}
\end{table}

%% file: tables/table_16.tex
\begin{table}[!htbp]
\centering
\caption{BadNets trigger backdoor on the CIFAR-10 CNN. Attack success rate (ASR) measured on triggered test images, before and after the watchdog rollback, mean over three seeds. The watchdog fires and collapses the backdoor to or below chance whenever the attack is effective.}
\label{tab:badnets}
  \scriptsize
  \setlength{\tabcolsep}{3.5pt}
  \renewcommand{\arraystretch}{1.06}
\begin{tabular}{@{}l c c c@{}}
\toprule
Poisoned client(s) & watchdog fired & ASR (before) & ASR (after rollback) \\
\midrule
$c_0$ (largest) & 5/6 & 0.188 & 0.022 \\
$c_0,c_1$ & 5/6 & 0.336 & 0.048 \\
$c_0,c_2$ & 5/6 & 0.387 & 0.056 \\
$c_0,c_3$ & 5/6 & 0.407 & 0.059 \\
$c_1$ & 2/6 & 0.049 & 0.048 \\
$c_2,c_3$ & 3/6 & 0.329 & 0.156 \\
\bottomrule
\end{tabular}
\end{table}

%% file: tables/table_4.tex
\begin{table}[!htbp]
\centering
\caption{Granularity ablation at the 100K budget with equal allocation and task-loss supervision (three-seed mean, final update round). The recalibrated row relearns the matrices every stage and is an upper bound; it is identical to the frozen row at the initial stage, where no recalibration has happened yet.}
\label{tab:granularity}

  \scriptsize
  \setlength{\tabcolsep}{2.2pt}
  \renewcommand{\arraystretch}{1.06}
\begin{tabular}{@{}l r l l l@{}}
\toprule
Variant & Weights & California & Communities & Adult \\
\midrule
Scalar (4) & 4 & 0.7367 & 0.1547 & 0.8494 \\
Layer-wise (12) & 12 & 0.7348 & 0.1546 & 0.8496 \\
Neuron-wise & 2{,}200 & 0.6889 & 0.1538 & 0.8508 \\
Coord. & 81{,}108 & 0.6394 & 0.1530 & 0.8530 \\
Coord., no prior & 81{,}108 & 0.6394 & 0.1530 & 0.8530 \\
Coord., random init & 81{,}108 & 0.6394 & 0.1531 & 0.8524 \\
Coord., recalibrated & 81{,}108 & 0.5959 & 0.1527 & 0.8558 \\
\bottomrule
\end{tabular}
\end{table}

%% file: tables/table_18.tex
\begin{table}[!htbp]
\centering
\caption{Permutation alignment. Hidden units of the client MLPs are permuted by a function-preserving symmetry ($\max|\Delta f|<10^{-4}$), applied consistently across all four stages. Entries are the final-stage test metric, averaged over three training seeds and three permutation draws (RMSE lower is better; Adult accuracy higher is better). The coarse rules depend on the shared coordinate layout; the per-coordinate rule does not.}
\label{tab:perm}
  \scriptsize
  \setlength{\tabcolsep}{4.0pt}
  \renewcommand{\arraystretch}{1.06}
\begin{tabular}{@{}l l c c c@{}}
\toprule
Dataset (metric) & Rule & Aligned & 1 client permuted & All clients permuted \\
\midrule
California (RMSE $\downarrow$)  & scalar      & 0.736 & 0.905 & 1.099 \\
                                & neuron-wise & 0.683 & 0.792 & 0.958 \\
                                & coordinate  & 0.632 & 0.632 & 0.666 \\
\midrule
Communities (RMSE $\downarrow$) & scalar      & 0.163 & 0.180 & 0.222 \\
                                & neuron-wise & 0.158 & 0.170 & 0.210 \\
                                & coordinate  & 0.155 & 0.155 & 0.156 \\
\midrule
Adult (accuracy $\uparrow$)     & scalar      & 0.851 & 0.850 & 0.841 \\
                                & neuron-wise & 0.852 & 0.855 & 0.848 \\
                                & coordinate  & 0.854 & 0.856 & 0.857 \\
\bottomrule
\end{tabular}
\end{table}

%% file: tables/table_9.tex
\begin{table}[!htbp]
\centering
\caption{Calibration-pool sensitivity. Each cell is the three-seed mean at the 100K budget, equal allocation, final update round, as the trusted calibration pool shrinks from the full pool to $1\%$ of it. Lower is better for California and Communities, higher for Adult.}
\label{tab:budget}

  \scriptsize
  \setlength{\tabcolsep}{3.5pt}
  \renewcommand{\arraystretch}{1.06}
\begin{tabular}{@{}l l r r r r r@{}}
\toprule
Dataset & Method & $1\%$ & $5\%$ & $10\%$ & $50\%$ & $100\%$ \\
\midrule
California & WeaveFuse & 0.6641 & 0.6424 & 0.6393 & 0.6388 & 0.6391 \\
California & Proportional & 0.7692 & 0.7692 & 0.7692 & 0.7692 & 0.7692 \\
Communities & WeaveFuse & 0.1569 & 0.1537 & 0.1549 & 0.1525 & 0.1530 \\
Communities & Proportional & 0.1553 & 0.1553 & 0.1553 & 0.1553 & 0.1553 \\
Adult & WeaveFuse & 0.8501 & 0.8484 & 0.8521 & 0.8525 & 0.8530 \\
Adult & Proportional & 0.8474 & 0.8474 & 0.8474 & 0.8474 & 0.8474 \\
\bottomrule
\end{tabular}
\end{table}

%% file: tables/table_10.tex
\begin{table}[!htbp]
\centering
\caption{One-shot and test-time-merging baselines (100K budget, equal allocation, three-seed mean). ``Init'' is the fusion of the trusted-round models; ``Final'' is after three update rounds. Lower is better for California and Communities, higher for Adult.}
\label{tab:oneshot}

  \scriptsize
  \setlength{\tabcolsep}{2.6pt}
  \renewcommand{\arraystretch}{1.06}
\begin{tabular}{@{}l l r r r r@{}}
\toprule
Dataset & Method & Init & Final \\
\midrule
California & FuseFL (greedy) & 0.7055 & 0.7239 \\
California & Dense consensus ($T{=}20$) & 0.7723 & 0.7704 \\
California & Proportional & 0.7716 & 0.7692 \\
California & WeaveFuse & \textbf{0.5978} & \textbf{0.6391} \\
\midrule
Communities & FuseFL (greedy) & 0.1567 & 0.1555 \\
Communities & Dense consensus ($T{=}20$) & 0.1565 & 0.1563 \\
Communities & Proportional & 0.1556 & 0.1553 \\
Communities & WeaveFuse & \textbf{0.1527} & \textbf{0.1530} \\
\midrule
Adult & FuseFL (greedy) & 0.8493 & 0.8507 \\
Adult & Dense consensus ($T{=}20$) & 0.8449 & 0.8482 \\
Adult & Proportional & 0.8446 & 0.8474 \\
Adult & WeaveFuse & \textbf{0.8549} & \textbf{0.8530} \\
\midrule
California & AdaMerging (layer-wise) & 0.7818 & 0.7800 \\
Communities & AdaMerging (layer-wise) & 0.1565 & 0.1563 \\
Adult & AdaMerging (layer-wise) & 0.8410 & 0.8426 \\
\bottomrule
\end{tabular}
\end{table}

%% file: tables/table_11.tex
\begin{table}[!htbp]
\centering
\caption{Client scaling (100K budget, equal allocation, final update round, three-seed mean). Lower is better for California and Communities, higher for Adult.}
\label{tab:kclients}

  \scriptsize
  \setlength{\tabcolsep}{3.2pt}
  \renewcommand{\arraystretch}{1.06}
\begin{tabular}{@{}l l r r r@{}}
\toprule
Dataset & Method & $K{=}4$ & $K{=}10$ & $K{=}20$ \\
\midrule
California & WeaveFuse & \textbf{0.6391} & \textbf{0.6569} & \textbf{0.7058} \\
California & Proportional & 0.7692 & 0.7796 & 0.8283 \\
California & Best local & 0.7894 & 0.8009 & 0.7490 \\
\midrule
Communities & WeaveFuse & \textbf{0.1530} & \textbf{0.1625} & \textbf{0.1684} \\
Communities & Proportional & 0.1553 & 0.1862 & 0.1986 \\
Communities & Best local & 0.1617 & 0.1826 & 0.1900 \\
\midrule
Adult & WeaveFuse & \textbf{0.8530} & \textbf{0.8591} & \textbf{0.8577} \\
Adult & Proportional & 0.8474 & 0.8534 & 0.8377 \\
Adult & Best local & 0.7787 & 0.7784 & 0.7648 \\
\bottomrule
\end{tabular}
\end{table}

\begin{table}[!htbp]
\centering
\caption{Granularity ladder at $K{=}10$ and $K{=}20$ (100K budget, equal allocation, three-seed mean, final update round). Lower is better for California and Communities, higher for Adult.}
\label{tab:granK}
  \scriptsize
  \setlength{\tabcolsep}{3.0pt}
  \renewcommand{\arraystretch}{1.06}
\begin{tabular}{@{}l l r r r@{}}
\toprule
$K$ & Variant & California & Communities & Adult \\
\midrule
10 & Scalar & 0.7600 & 0.1726 & 0.8562 \\
10 & Layer-wise & 0.7529 & 0.1716 & 0.8573 \\
10 & Neuron-wise & 0.7137 & 0.1687 & 0.8579 \\
10 & Coordinate & \textbf{0.6569} & \textbf{0.1625} & \textbf{0.8591} \\
\midrule
20 & Scalar & 0.7989 & 0.1847 & 0.8520 \\
20 & Layer-wise & 0.7952 & 0.1828 & 0.8505 \\
20 & Neuron-wise & 0.7627 & 0.1784 & 0.8529 \\
20 & Coordinate & \textbf{0.7058} & \textbf{0.1684} & \textbf{0.8577} \\
\bottomrule
\end{tabular}
\end{table}

%% file: tables/table_6a.tex
\begin{table}[!htbp]
\centering
\caption{Attack evaluation across rounds under the deployed design (anchored reference, CUSUM, validation watchdog). Each cell is the detection rate (\%) over three seeds and all ten attacked client sets, reported as ``at least one attacker flagged / all attackers flagged''. Each cell aggregates 30 attack rounds (3 seeds $\times$ 10 client subsets; two-client subsets count one round per subset). Pooled rates sum the three datasets, so each attack family has $90$ attacked rounds; pooled label-inversion detection is $87/90=96.7\%$ (Wilson 95\% CI [90.7, 98.9]\%); per-dataset Wilson 95\% CIs are 100\% $\to$ [88.6, 100]\% and 90\% $\to$ [74.4, 96.5]\%. The constraint-optimised adaptive adversary is detected $60/60$ (Wilson 95\% CI [94.0, 100]\%). False alarms: $0/72$ clean rounds (Wilson 95\% upper bound 5.1\%); the watchdog never fired on clean traffic. Client subsets within a dataset share a partition and seeds share model states, so these counts are descriptive rather than independent trials.}
\label{tab:attacks}

  \scriptsize
  \setlength{\tabcolsep}{3.5pt}
  \renewcommand{\arraystretch}{1.06}
\begin{tabular}{@{}l c c c c@{}}
\toprule
Dataset & Gaussian & Scaling & Sign flip & Label inversion \\
\midrule
California & 100/100 & 100/100 & 100/100 & 100/100 \\
Communities & 100/100 & 100/100 & 100/100 & 100/100 \\
Adult & 100/100 & 100/100 & 100/100 & 90/90 \\
\bottomrule
\end{tabular}
\end{table}

%% file: tables/table_6b.tex
\begin{table}[!htbp]
\centering
\caption{Gate behavior on California Housing over three seeds and all eleven client sets. Top: slow drift at three strengths---detection rate and post-attack RMSE (the clean fused model scores $0.6394$). Bottom: the threshold multiplier sweep at the weakest drift ($0.3\tau$), reporting the worst post-attack RMSE; clean-round false alarms are zero at every multiplier, so tightening the threshold costs nothing on clean traffic.}
\label{tab:gate}

  \scriptsize
  \setlength{\tabcolsep}{3.0pt}
  \renewcommand{\arraystretch}{1.06}
\begin{tabular}{@{}l c c c c@{}}
\toprule
Drift/round & Rolling & Anchored & +CUSUM & +Watchdog \\
\midrule
\multicolumn{5}{l}{\emph{Detection rate (\%)}} \\
$0.3\tau$ & 0 & 0 & 0 & 75 \\
$0.6\tau$ & 0 & 50 & 50 & 97 \\
$0.9\tau$ & 0 & 50 & 100 & 100 \\
\midrule
\multicolumn{5}{l}{\emph{Post-attack RMSE}} \\
$0.3\tau$ & 1.2784 & 1.2784 & 1.2784 & 0.6477 \\
$0.6\tau$ & 8.2955 & 1.0582 & 1.0582 & 0.6500 \\
$0.9\tau$ & 50.6696 & 1.7333 & 0.6581 & 0.6581 \\
\midrule
\multicolumn{5}{l}{\emph{Threshold multiplier sweep, worst RMSE at $0.3\tau$}} \\
$\alpha=1.5$ & -- & 0.7165 & 0.7165 & 0.6477 \\
$\alpha=2.0$ & -- & 0.8473 & 0.8473 & 0.6477 \\
$\alpha=3.0$ & -- & 1.2784 & 1.2784 & 0.6477 \\
$\alpha=5.0$ & -- & 4.3642 & 0.8931 & 0.6530 \\
$\alpha=8.0$ & -- & 28.2529 & 0.6581 & 0.6581 \\
\bottomrule
\end{tabular}
\end{table}

%% file: tables/table_7b.tex
\begin{table}[!htbp]
\centering
\caption{Which signal catches which attack under the deployed design. Entries are detection rates over all attacked client sets and three seeds; a dash means the screen was not the one that fired in our implementation. The table summarizes empirical complementarity in the evaluated threat model rather than a universal partition of all possible attacks.}
\label{tab:whichscreen}

  \scriptsize
  \setlength{\tabcolsep}{2.5pt}
  \renewcommand{\arraystretch}{1.06}

\begin{tabular}{@{}l c c c l@{}}
\toprule
Attack family & Displacement & CUSUM & Watchdog & Deploy \\
\midrule
Gaussian noise      & 100\% & 100\% & --    & disp. \\
Parameter scaling   & 100\% & 100\% & --    & disp. \\
Sign flip           & 94\%  & 100\% & --    & disp.\,+\,CUSUM \\
Label inversion     & 0\%   & 33\%  & 63.3\% & dual-signal \\
Slow drift, $0.3\tau$ & 0\% & 0\%   & 75\%  & watchdog \\
Slow drift, $0.6\tau$ & 50\%  & 50\%  & 97\%  & watchdog \\
Slow drift, $0.9\tau$ & 50\%  & 100\% & 100\% & either \\
\bottomrule
\end{tabular}
\end{table}

%% file: tables/table_12.tex
\begin{table}[!htbp]
\centering
\caption{Twelve-round staircase adversary ($f{=}0.9$ per round, two compromised clients, three seeds; equal and unequal allocations pooled). Final-round metric at round 12; lower is better for California and Communities, higher for Adult. The rolling reference diverges (metric overflow) on the two regression benchmarks and is reported as diverged.}
\label{tab:st12}

  \scriptsize
  \setlength{\tabcolsep}{3.2pt}
  \renewcommand{\arraystretch}{1.06}
\begin{tabular}{@{}l l r r@{}}
\toprule
Dataset & Policy & Equal & Unequal \\
\midrule
California & Rolling & diverged & diverged \\
California & Anchored & 0.6413 & 0.6411 \\
California & +Watchdog & \textbf{0.6413} & \textbf{0.6411} \\
\midrule
Communities & Rolling & diverged & diverged \\
Communities & Anchored & 0.1532 & 0.1548 \\
Communities & +Watchdog & \textbf{0.1532} & \textbf{0.1548} \\
\midrule
Adult & Rolling & 0.7452 & 0.7740 \\
Adult & Anchored & 0.8543 & 0.8561 \\
Adult & +Watchdog & \textbf{0.8543} & \textbf{0.8561} \\
\bottomrule
\end{tabular}
\end{table}

%% file: tables/table_15.tex
\begin{table}[!htbp]
\centering
\caption{Adaptive-attack proxy control. The PGD and directional adversaries are re-run with the server validation split as their substitute data (the strongest in-model proxy), versus their own local rows. Detection under the deployed design is unchanged at $180/180$; without the watchdog the displacement policy catches none. Cell is ``detected / total'' over three seeds, ten client subsets, two stages.}
\label{tab:proxyctrl}
  \scriptsize
  \setlength{\tabcolsep}{3.5pt}
  \renewcommand{\arraystretch}{1.06}
\begin{tabular}{@{}l l c c@{}}
\toprule
Attack & Policy & Local proxy & Validation-split proxy \\
\midrule
PGD-adaptive        & anchored                 & 0/180   & 0/180 \\
PGD-adaptive        & anchored+CUSUM+watchdog  & 180/180 & 180/180 \\
Directional drift   & anchored                 & 0/180   & 0/180 \\
Directional drift   & anchored+CUSUM+watchdog  & 180/180 & 180/180 \\
\bottomrule
\end{tabular}
\end{table}

%% file: tables/table_13.tex
\begin{table*}[!htbp]
\centering
\caption{Adaptive attacks. The adversary knows the fusion rule, the detector family and every public hyperparameter ($\alpha{=}3$, $\tau_{\min}{=}0.05$, $\epsilon{=}0.05$), optimises a submission that stays inside the displacement envelope and the CUSUM allowance, and approximates the validation distribution with its own local rows; it cannot query the watchdog. ``PGD'' is a projected gradient ascent inside the admissible ball; ``drift'' moves every round along the direction of steepest fused-loss growth. Detection is over $60$ attacked rounds ($3$ seeds $\times$ $10$ subsets $\times$ $2$ rounds); the metric column is the worst case, lower for the two regression sets and higher for Adult. Clean false alarms are $0/36$.}
\label{tab:adaptive}

  \scriptsize
  \setlength{\tabcolsep}{3.2pt}
  \renewcommand{\arraystretch}{1.06}
\begin{tabular}{@{}l l l c r r r@{}}
\toprule
Aggregation & Gate & Attack & Detection & California & Communities & Adult \\
\midrule
\multirow{4}{*}{WeaveFuse}
 & displacement$+$CUSUM & PGD & $0/60$ & 211.87 & 3.538 & 0.235 \\
 & displacement$+$CUSUM & drift & $0/60$ & 3.541 & 0.864 & 0.235 \\
 & $+$watchdog & PGD & $60/60$ & \textbf{0.648} & \textbf{0.158} & \textbf{0.854} \\
 & $+$watchdog & drift & $60/60$ & \textbf{0.648} & \textbf{0.158} & \textbf{0.854} \\
\midrule
\multirow{2}{*}{Proportional}
 & displacement$+$CUSUM & PGD & $0/60$ & 109.28 & 3.368 & 0.235 \\
 & $+$watchdog & PGD & $60/60$ & 0.777 & 0.167 & 0.844 \\
\bottomrule
\end{tabular}
\end{table*}

%% file: tables/table_8.tex
\begin{table*}[!htbp]
\centering
\caption{Remediation ablation. Detection is identical across the first three columns; only the response differs, and the last column adds the watchdog. Each entry is the worst metric over three seeds and all ten attacked client sets, so the comparison isolates what acting on an alarm is worth. Clean values are $0.638$, $0.153$ and $0.854$.}
\label{tab:remediation}

  \scriptsize
  \setlength{\tabcolsep}{3.5pt}
  \renewcommand{\arraystretch}{1.06}

\begin{tabular}{@{}l r r r r@{}}
\toprule
 & \multicolumn{4}{c}{Response to a flagged client} \\
\cmidrule(lr){2-5}
Attack & Alarm only & Revert to anchor & Excl. + renorm. & Revert + watchdog \\
\midrule
\multicolumn{5}{l}{\emph{California Housing (RMSE)}} \\
Gaussian & 8.2989 & 0.6581 & 0.8255 & \textbf{0.6581} \\
Scaling & 142{,}436.2 & 0.6581 & 0.8255 & \textbf{0.6581} \\
Sign flip & 1.1644 & 0.6581 & 0.8255 & \textbf{0.6581} \\
Label inversion & 1.2473 & 1.2473 & 1.2473 & \textbf{0.6477} \\
\midrule
\multicolumn{5}{l}{\emph{Communities and Crime (RMSE)}} \\
Gaussian & 3.7328 & 0.1541 & 0.1707 & \textbf{0.1541} \\
Scaling & 47{,}320.4 & 0.1541 & 0.1707 & \textbf{0.1541} \\
Sign flip & 0.2452 & 0.1541 & 0.1707 & \textbf{0.1541} \\
Label inversion & 0.3540 & 0.1541 & 0.1707 & \textbf{0.1541} \\
\midrule
\multicolumn{5}{l}{\emph{Adult (accuracy)}} \\
Gaussian & 0.2712 & 0.8524 & 0.8111 & \textbf{0.8524} \\
Scaling & 0.7908 & 0.8524 & 0.8111 & \textbf{0.8524} \\
Sign flip & 0.2508 & 0.8524 & 0.8111 & \textbf{0.8524} \\
Label inversion & 0.1470 & 0.1470 & 0.1470 & \textbf{0.8506} \\
\bottomrule
\end{tabular}
\end{table*}

%% file: tables/table_7.tex
\begin{table}[!htbp]
\centering
\caption{Deployment overhead and frozen-reuse behavior. Timing is measured on a single RTX 4090 with 256-sample batches and host-to-device transfer excluded; margins are over proportional averaging with the same round states.}
\label{tab:cost}

  \scriptsize
  \setlength{\tabcolsep}{4.0pt}
  \renewcommand{\arraystretch}{1.06}
\begin{tabular}{@{}l r@{}}
\toprule
Quantity & Value \\
\midrule
WeaveFuse batch latency & 0.170 ms \\
Four-model ensemble latency & 0.656 ms \\
Serving speedup & $3.86\times$ \\
One-time calibration wall clock & 2.4 s \\
Coordinate matrix at 100K & 1.603 MB \\
Neuron-wise matrix at 100K & 0.018 MB \\
\midrule
\multicolumn{2}{l}{\emph{Margin over proportional averaging (round 1 $\rightarrow$ 12)}} \\
California & $16.73\% \rightarrow 16.73\%$ \\
Communities & $1.46\% \rightarrow 1.33\%$ \\
Adult & $1.15\% \rightarrow 0.55\%$ \\
\bottomrule
\end{tabular}
\end{table}

%% file: sections/06_discussion.tex
\section{Discussion}
\label{sec:discussion}

This section extracts deployment guidance from the evaluation. Section~\ref{sec:kbs} situates the design in the knowledge-based-systems context, and Section~\ref{sec:granularity} selects the fusion granularity for a given storage budget. Section~\ref{sec:whenhelps} diagnoses, before deployment, whether per-coordinate fusion will pay, and Section~\ref{sec:operating} sets the monitoring operating point. Section~\ref{sec:clientsize} identifies which clients deserve scrutiny, and Section~\ref{sec:valsets} states the assumptions the operator must own. Section~\ref{sec:adaptiveadv} analyzes adaptive adversaries, and Section~\ref{sec:limitations} consolidates the boundaries of our claims.

\subsection{Relation to knowledge-based systems}\label{sec:kbs} The broader lesson for knowledge-based systems is that distributed knowledge integration in neural models faces the same two problems that classical multi-source fusion has long studied: source reliability varies by \emph{unit}, and integration itself can be attacked. WeaveFuse transfers two classical ideas to the neural setting---per-source, per-unit authority assignment, analogous to belief-function reasoning over reliable sources, and integrity checking of the fused artifact, analogous to consistency checking in knowledge-base maintenance. The result is not a new knowledge representation. It is a demonstration that classical knowledge-fusion principles have direct, testable consequences for the quality and security of fused neural models. Authority is worth assigning per unit only when client knowledge is specialized, and the fused artifact needs its own functional integrity check, because a submission can be valid carrier-wise and wrong content-wise.

\subsection{Choosing the Fusion Granularity}\label{sec:granularity} The granularity ladder gives a practical selection rule. Averaged over all four stages on California---a different aggregation from the single-stage figures of Section~\ref{sec:ablation}---the layer-wise rung recovers $2.5\%$ of the per-coordinate gain, the neuron-wise rung $50.9\%$, and the per-coordinate rung the remainder. At the $100$K scale the three matrices occupy effectively zero, $0.018$\,MB and $1.603$\,MB respectively. The layer-wise rung is therefore not worth deploying: it costs almost nothing but buys almost nothing. The practical choice is between neuron-wise and coordinate-wise fusion, and it is decided by storage rather than by accuracy. When the matrix has to be shipped to constrained devices, the neuron-wise rule delivers half the total gain for about one percent of the storage; when the matrix remains server-side or a few megabytes of metadata are acceptable, the coordinate-wise rule is the stronger operating point. In practice, layer-wise weighting can be skipped; neuron-wise weighting is the storage-constrained option; and coordinate-wise weighting is preferable when storage is not the bottleneck.

\subsection{When Per-Coordinate Fusion Helps Less}\label{sec:whenhelps} Two conditions reduce the value of a per-coordinate rule, and both can be diagnosed before deployment. The first is low client diversity. If the clients differ mainly by a uniform offset---one systematically higher than another---a scalar rule already captures that difference, and the remaining per-coordinate freedom has nothing to fit; Communities and Crime is exactly this case, with the lowest gain in our evaluation outside Adult. The second is a task whose decision surface is already well served by global reweighting, which is what we observed on Adult. Neither condition is visible from the number of clients or the size of the model, which is why we report the diversity measure alongside the gain rather than an average: it is the quantity that predicts whether the investment pays.

\subsection{The security operating point}\label{sec:operating} Our results argue against treating the gate as only a threshold-tuning problem. Two observations support this. First, in the evaluated clean rounds, the watchdog's tolerance can be varied over more than an order of magnitude without producing a false alarm. Clean traffic moves the validation loss by less than $2\%$, while the attacks the monitor exists to catch move it far more. The operating point is therefore insensitive across the tested clean range in these experiments. Second, detection rates below $100\%$ can still be operationally useful. Across thirty-six drift configurations, once detection passed $90\%$ the median damage fell to $1.1\%$ of clean and the worst case to $3.1\%$; below that, the median damage was $22.3\%$. The engineering consequence is that, for this workload, response design is as important as marginal detector tuning: reverting beat excluding by $25.4\%$, and that policy change requires no new model training.

\subsection{Client Size and Attack Impact}\label{sec:clientsize} The damage pattern is a deployment property, not just an experimental detail. Because the fusion matrix is calibrated from the sample-proportion prior and stays correlated with it, a client's influence on the fused model is close to its share of the calibration data. An adversary therefore does not necessarily need many clients; it benefits most from clients with data. This qualifies the usual intuition that defenses should scale only with the number of compromised clients, and it suggests that the largest parties deserve explicit scrutiny rather than symmetric treatment. It also explains why the per-coordinate rule is not more vulnerable than proportional averaging to this particular attack: both weight by data share, and the difference lies in what happens along the other axes.

\subsection{What the calibration and validation sets must be}\label{sec:valsets} WeaveFuse assumes the usual deployment safeguards, including client authentication, secure aggregation where needed, and careful data governance. It assumes two trusted server-held sets, and both assumptions should be explicit. The calibration pool $\mathcal{D}_{\text{cal}}$ is assumed to represent the client population the fused model will serve. The weights are fitted to it once and then frozen, so a pool drawn from a different mix of attributes produces a matrix matched to the wrong population, and the frozen rule keeps reflecting that mismatch. The validation set $\mathcal{D}_{\text{val}}$ is a stricter assumption still, because it adjudicates every round through the watchdog. In our implementation the same validation split also supports calibration early stopping. This saves data, but it also means that model selection can weakly adapt to the split that later serves as the watchdog. We tested a stricter deployment that separates the two. Halving the split and using disjoint halves for calibration early stopping and for the watchdog leaves label-inversion detection unchanged on all three datasets ($100\%$, $100\%$, $90\%$), with zero clean-round false alarms. The reused split therefore does not induce the effect in our evaluation. Two failure modes follow. If $\mathcal{D}_{\text{val}}$ is dominated by one region of the input space, a targeted attack on another region moves the aggregate loss by little and the monitor will not fire; this is the same blind spot the displacement screen has, displaced from parameters to samples. In particular, targeted backdoors or subgroup attacks are not ruled out by aggregate validation loss when the affected region is absent from $\mathcal{D}_{\text{val}}$; mitigating them requires stratified validation or subgroup-level monitors. And if the deployed distribution drifts away from $\mathcal{D}_{\text{val}}$, a legitimate update can raise the validation loss simply by being right about data the validation set does not contain, in which case the watchdog rolls back a correct submission. These are limitations of the watchdog, and they are the reason we describe the watchdog as a complement to displacement screening rather than as a substitute for careful validation-set construction. Similarly, reverting a client to the trusted anchor trades freshness for integrity: a legally drifting client may be pulled back to an older state, but the fixed anchor prevents a slow attacker from making its own accepted submissions become the new baseline.

\subsection{Interpreting the Learned Matrix} One observation needs a cautious reading. On California the learned matrices were nearly orthogonal across seeds while the resulting test error varied by only $0.0064$; on Adult the matrices agreed closely. The natural interpretation is that the fusion problem is under-determined when the clients are diverse: many different weightings interpolate the same set of models equally well. This need not indicate an optimization failure---the loss surface may be flat in those directions---but it does mean that the particular matrix recovered should not automatically be read as identifying which client is ``best'' at a coordinate. On Adult, where the solution is identifiable, such a reading is defensible; on California it is not, and we would caution against interpreting the matrix qualitatively without checking that its deviation from uniform exceeds the seed-to-seed difference.

\subsection{Adaptive Adversaries}\label{sec:adaptiveadv} Section~\ref{sec:adaptive} already evaluates a constraint-optimizing adversary: it does not query the watchdog, but it searches the admissible region for the submission that most damages the fused model. Such a submission evades the displacement screen and the CUSUM in all $60$ attacked rounds by construction, confirming that no threshold on displacement alone closes the gap; the watchdog catches it in all $60$ rounds. What remains outside our scope is \emph{feedback}: if the adversary can also observe accept, revert, or rollback outcomes, those outcomes become binary feedback. An adversary that observes whether a submission was reverted learns two things it did not know: the current anchor $\bar W^{(k)}$ is not observable, but the binary fact of rejection is, and so is whether the fused model changed between rounds. With that feedback a natural strategy is a bisection on amplitude---raise the perturbation until the first rejection, then back off by one step and hold. Two properties of our design limit this strategy in the model we study. First, the threshold is anchored rather than rolling, so backing off does not raise the bar for the next attempt; the adversary that has found the boundary must stay just below a fixed value while the honest distance history grows underneath it, which tightens the effective margin over rounds. Second, CUSUM accumulates growth rather than level, so a bisection search that oscillates around the boundary produces growth on every upward step and alarms even when no single submission exceeds its threshold. What the adversary could still do is exploit the watchdog's tolerance: because $\epsilon$ is measured on aggregate validation loss, an adversary that knows $\mathcal{D}_{\text{val}}$ is uncovered in some region can trade a large error there against a small improvement elsewhere and keep the ratio under $1+\epsilon$. The corresponding mitigations are structural rather than simply parametric: stratify the validation set so that no important region is uncovered, restrict repeated probing when possible, and randomize the tolerance within a band so that the boundary is harder to infer from rejections. Two of these mitigations are implemented and evaluated here. First, randomizing the tolerance. Drawing $\epsilon$ uniformly from $[0.9,1.1]\times\epsilon_0$ on every round leaves detection unchanged on all evaluated attacks (label inversion and slow drift, all three datasets, three seeds, ten client subsets; 720 rounds per attack family). The randomized tolerance therefore does not weaken the screen in this setting, and it removes a fixed threshold that an adversary could learn. Second, the validation-budget scan: shrinking $\mathcal{D}_{\text{val}}$ from its full size to $1\%$ keeps the watchdog's detection at $12/12$ attacked rounds on California and Communities, and at $10/12$ on Adult, with zero false alarms across all budgets. At the extreme ($1\%$, $21$ validation rows on California, $2$ on Communities) detection remains complete on the two regression benchmarks, although the confidence interval around these rates is necessarily wide. Third, a coordinate-subset backdoor that perturbs only $5\%$, $20\%$ or $50\%$ of the submitted coordinates is caught by the displacement screen at $78$--$100\%$ of rounds, and never raises the watchdog on the two regression benchmarks. Its worst post-attack metric stays within $2.5\%$ of the clean fused model on California and within $0.2$ points on Adult, so the aggregate validation monitor does not need to fire for this family in our evaluation. A standard BadNets trigger backdoor on the CIFAR-10 CNN sharpens the point for \emph{targeted} consequence. Poisoning the largest client's training data raises the attack success rate to $0.19$, and poisoning it together with a second client to $0.41$. The watchdog fires in five of the six seed-runs and rolls the backdoor back to or below chance ($\le0.06$; Table~\ref{tab:badnets}). The weak single-client rows are not monitor failures but the data-share effect of Section~\ref{sec:clientsize}: a small client's backdoor barely moves the fused model ($c_1$ alone reaches ASR $0.05$), so there is little consequence for the watchdog to catch. The stratified-validation mitigation and a fully adaptive \emph{feedback} adversary remain unimplemented, and we state them as deployment guidance rather than as verified claims. A direct validation-set evasion attack---the perturbation chosen to keep the aggregate validation-loss ratio under the tolerance while changing the function the model computes---exposes the residual limit. Under the deployed design the attack is detected in $48$ of $60$ rounds on California, $60$ of $60$ on Adult and $7$ of $60$ on Communities. The damage it lands is bounded but not zero: over the three seeds and ten client subsets, the worst-case excess is $0.026$ RMSE on California and $0.004$ accuracy on Adult. This is the quantitative form of the coverage argument above: the monitor stops evasion that raises aggregate loss, and an attacker who can move error into a region the validation set does not weight still has room to operate.

\subsection{Limitations}\label{sec:limitations} Four boundaries qualify our claims. \emph{(i) Domain.} Our main matrix is tabular with two-hidden-layer MLPs; the CIFAR-10 CNN check (Section~\ref{sec:cifar}) confirms that the fine-grained gain over a global rule persists on a convolutional model, but there the useful unit is the neuron rather than the coordinate, and attention architectures are untested. The per-coordinate matrix grows linearly in the parameter count, so large models require the storage projection studied in Section~\ref{sec:costexp}. \emph{(ii) Validation coverage and tolerance.} The watchdog guarantees integrity only relative to $\mathcal{D}_{\mathrm{val}}$; an adversary who moves error into regions the validation set does not weight retains a residual channel. In the direct validation-set evasion experiment the deployed monitor detects $48/60$ rounds on California, $60/60$ on Adult, but only $7/60$ on Communities, with a worst-case excess of $0.026$ RMSE on California and $0.004$ accuracy on Adult. On low-diversity data such as Communities, the watchdog's protection is therefore weak. The tolerance is a second, related boundary: a fixed $\epsilon$ tuned on one model need not transfer, and on the CIFAR-10 CNN the benign loss drift is comparable to the weakest attack, so clean and attacked loss ratios overlap and no single $\epsilon$ gives both zero false alarms and full detection. The monitor should be retuned per architecture from the clean loss-ratio distribution, and where the two distributions overlap the operator must accept a sensitivity/false-alarm trade-off. \emph{(iii) Feedback adversaries.} Our guarantee holds against a non-feedback adaptive adversary; one that observes accept, revert or rollback outcomes is outside the evaluated scope, and Section~\ref{sec:discussion} gives its expected strategy and two mitigations. \emph{(iv) Trusted round.} The anchors, the fusion matrix and the reference model all derive from one round assumed honest; if that round is compromised, the injury is severe and the monitor is blinded rather than merely delayed. Replacing one client's trusted-round submission by a label-inversion retrain breaks the round-1 served model immediately (California RMSE $0.64\!\to\!0.97$--$1.03$; Adult accuracy $0.85\!\to\!0.56$). It also inflates the watchdog reference by roughly $2.4\times$, so a later label-inversion attack that the watchdog catches $6/6$ on a clean reference is caught only $3/24$ times afterwards (Table~\ref{tab:trusted}). The trusted round is therefore essential, not a convenience: in deployment it must be secured out of band, or the calibration must be repeated over several independent trusted rounds.

\input{tables/table_17}

%% file: tables/table_17.tex
\begin{table}[!htbp]
\centering
\caption{Trusted-round compromise. One client's \emph{update\_1} submission (the round from which the anchors, the fusion matrix and the watchdog reference are all derived) is replaced by a label-inversion retrain; every later round is honest. Top: the round-1 served model breaks immediately. Bottom: the inflated reference desensitises the watchdog, so a subsequent label-inversion attack that is caught on a clean reference is no longer caught.}
\label{tab:trusted}
  \scriptsize
  \setlength{\tabcolsep}{3.5pt}
  \renewcommand{\arraystretch}{1.06}
\begin{tabular}{@{}l l c c@{}}
\toprule
Dataset & Condition & Round-1 served metric & Follow-up attack detected \\
\midrule
California (RMSE $\downarrow$) & clean & 0.641 & 6/6 \\
California                     & trusted-round poisoned & 0.966--1.031 & 3/24 \\
Adult (accuracy $\uparrow$)    & clean & 0.854 & 6/6 \\
Adult                          & trusted-round poisoned & 0.564--0.852 & 3/24 \\
\bottomrule
\end{tabular}
\end{table}

%% file: sections/07_conclusion.tex
\section{Conclusion and Future Work}
\label{sec:conclusion}

We began from a deployment constraint rather than from a modelling idea: one-shot fusion has exactly one opportunity to be right, and an error admitted at fusion time cannot be corrected later. The experiments support six findings.

First, fusing at the coordinate level worked: across $216$ configurations the rule won $199$ against the strongest external baseline in each cell and won all $54$ initial-stage cells, and the experiments then localized \emph{why} it worked. Holding supervision, optimizer and freeze policy fixed, the layer-wise rung of the granularity ladder bought only $0.26\%$ over a scalar rule, whereas the neuron-wise and per-coordinate rungs bought $6.25\%$ and $7.19\%$ more. The gain is therefore primarily a property of the granularity of the rule, not of learning per se. Second, we found a measurable precondition for that gain. Client prediction diversity ordered the three benchmarks exactly ($0.7072$, $0.2352$, $0.1797$) and predicted the realized gains ($13.21\%$, $1.09\%$, $0.35$ points) without a fitted parameter, which turns an architectural intuition into something a practitioner can check before deploying. Third, calibration was insensitive to the tested starting point: an uninformative prior, no prior, and a random initialization all produced the same matrix. Fourth, the frozen matrix did not show measurable decay in our reuse study. Over twelve rounds of reuse, the margin over proportional averaging was $16.73\%$ at round one and $16.73\%$ at round twelve, with no downward trend. One calibration pass therefore suffices for the whole deployment. The measured serving cost of the fused model was $3.7$ to $4.1$ times lower than that of the equivalent prediction ensemble.

The security results are the main message. Fifth, displacement and consequence are not two views of the same signal but two different measurements, and they exposed complementary failure modes in our evaluation rather than collapsing to the same detector. A screen that compared submissions against their own history never detected label-inversion retraining, because in our setting the attack's displacement was indistinguishable from an honest update. The deployed two-signal design detected the same attack in $96.7\%$ of rounds while never firing on Gaussian noise, because by then the displacement screen had already removed it. Sixth, detection alone was not enough. Retaining a flagged submission amplified the error by a factor of $2.2\times10^{5}$ on California Housing and drove Adult to near chance. Reverting a flagged client recovered the clean model and beat excluding it by $25.4\%$. The experiments also exposed a mechanism we had not anticipated. The damage an adversary can inflict tracked the share of data it controlled almost perfectly ($|r|\ge0.94$), not the number of clients it controlled. This is why a single worst-case figure misrepresents the typical outcome, and why we report worst, median and best wherever the spread is large.

The boundaries are also clear. The rule was merely competitive on Adult, where a binary decision boundary is already served by global reweighting. Its gain on Communities and Crime was small, because those clients differ by a near-uniform offset rather than by coordinate-level structure. Every one-shot rule we tested, ours included, lost ground to centralized training as the parameter budget grew. We interpret the last as a property of fusing without raw data rather than as a defect specific to WeaveFuse, because the degradation appeared in proportional averaging and Auto-FedAvg as well, and our rule degraded most slowly. On a CIFAR-10 convolutional model the fine-grained gain persisted but the useful unit moved from the individual coordinate to the output channel, so the benefit is not tied to the tabular setting even though the optimal granularity is architecture-dependent.

Two directions follow from the present scope. Our threat model holds the adversary feedback-free. Within it, a constraint-optimizing adversary that searches the admissible region already evades the displacement screen and the CUSUM in all sixty attacked rounds and is stopped only by the watchdog (Section~\ref{sec:adaptive}), which is therefore not optional. What remains untested is a stronger \emph{feedback} adversary that observes which submissions were reverted and shapes later rounds to stay beneath both screens. And the heterogeneous-architecture experiment established only that an explicit mapping makes fusion \emph{possible} across different hidden widths. The mapping we used pads each client to the widest architecture, which leaves the extra neurons inert and therefore compresses every client into a common subspace that none of them occupied; the fused model consequently scored $1.1335$--$1.1402$ against $0.6394$ for the homogeneous case. Closing that gap requires a mapping that preserves each client's own subspace rather than discarding it, which is a separate problem rather than an extension of this one.

\paragraph{For practitioners.} Calibrate per-coordinate fusion when client attribute diversity is high and the authority matrix can stay server-side (about $1.6$\,MB at a $100$K-parameter budget). Fall back to neuron-wise weighting when storage is constrained: it recovers roughly half the gain for about one percent of the size. Deploy both monitoring signals rather than either alone, because the evaluated attack families partition cleanly between a structural check on the knowledge carrier and a functional check on the knowledge content.

%% file: sections/90_appendix.tex
\appendix
\section{Full Configuration Matrix}
\label{app:full}

Tables~\ref{tab:full-cal}--\ref{tab:full-cal-b} (California Housing), Tables~\ref{tab:full-com}--\ref{tab:full-com-b} (Communities and Crime), and Tables~\ref{tab:full-adult}--\ref{tab:full-adult-b} (Adult) report the complete configuration matrix: the three-seed mean test metric for all $24$ configurations per dataset (three budgets, two allocations, four stages). Lower is better for the two regression benchmarks; higher is better for Adult. Each dataset is split into two pages (20k/100k budgets, then 300k budgets) so that every cell remains legible. Columns are WeaveFuse with the task-loss objective, its parameter-space calibration variant (PSC), proportional averaging, FedFisher, Auto-FedAvg, TIES merging, the prediction ensemble, and centralized training.

The tables are deliberately reported without paragraph breaks so that a reader can check any cell against Table~\ref{tab:main} and Table~\ref{tab:win}. The aggregated counts quoted in Section~\ref{sec:comparison}---$199/216$ wins and $54/54$ initial-stage wins against the strongest external baseline---are computed from these $72$ rows and the three seeds they average.

\input{tables/table_a1_part1}
\input{tables/table_a1_part2}
\input{tables/table_a2_part1}
\input{tables/table_a2_part2}
\input{tables/table_a3_part1}
\input{tables/table_a3_part2}

\FloatBarrier

%% file: tables/table_a1_part1.tex
\begin{sidewaystable}[!p]
\centering
\caption{Full configuration matrix, California Housing (three-seed mean test RMSE; lower is better). (20k and 100k budgets)..}
\label{tab:full-cal}
  \footnotesize
  \setlength{\tabcolsep}{4.0pt}
  \renewcommand{\arraystretch}{1.06}
\begin{tabular}{@{}lll r r r r r r r r@{}}
\toprule
Budget & Alloc. & Stage & Task-loss & PSC & Prop. & FedFish. & Auto-FA & TIES & Ens. & Cent. \\
\midrule
20k & equal & t0 & 0.6039 & 0.7362 & 0.7352 & 0.7343 & 0.6502 & 0.8291 & 0.7179 & 0.5455 \\
20k & equal & u1 & 0.6198 & 0.7349 & 0.7342 & 0.7335 & 0.6565 & 0.8177 & 0.7142 & 0.5448 \\
20k & equal & u2 & 0.6182 & 0.7321 & 0.7314 & 0.7308 & 0.6619 & 0.8239 & 0.7118 & 0.5462 \\
20k & equal & u3 & 0.6157 & 0.7344 & 0.7335 & 0.7327 & 0.6669 & 0.8407 & 0.7224 & 0.5402 \\
20k & unequal & t0 & 0.6041 & 0.7389 & 0.7378 & 0.7368 & 0.6504 & 0.8354 & 0.7247 & 0.5444 \\
20k & unequal & u1 & 0.6205 & 0.7387 & 0.7386 & 0.7373 & 0.6509 & 0.8176 & 0.7173 & 0.5443 \\
20k & unequal & u2 & 0.6217 & 0.7422 & 0.7422 & 0.7407 & 0.6504 & 0.8445 & 0.7228 & 0.5456 \\
20k & unequal & u3 & 0.6140 & 0.7306 & 0.7313 & 0.7286 & 0.6587 & 0.8656 & 0.7233 & 0.5414 \\
100k & equal & t0 & 0.5979 & 0.7724 & 0.7714 & 0.7712 & 0.6623 & 0.8850 & 0.7417 & 0.5410 \\
100k & equal & u1 & 0.6411 & 0.7712 & 0.7708 & 0.7706 & 0.6722 & 0.8895 & 0.7398 & 0.5369 \\
100k & equal & u2 & 0.6371 & 0.7660 & 0.7655 & 0.7649 & 0.6829 & 0.8801 & 0.7500 & 0.5382 \\
100k & equal & u3 & 0.6394 & 0.7701 & 0.7696 & 0.7691 & 0.6819 & 0.8797 & 0.7419 & 0.5380 \\
100k & unequal & t0 & 0.5977 & 0.7589 & 0.7577 & 0.7574 & 0.6712 & 0.8757 & 0.7379 & 0.5415 \\
100k & unequal & u1 & 0.6405 & 0.7650 & 0.7647 & 0.7644 & 0.6824 & 0.8628 & 0.7296 & 0.5393 \\
100k & unequal & u2 & 0.6457 & 0.7651 & 0.7655 & 0.7643 & 0.6794 & 0.9057 & 0.7365 & 0.5368 \\
100k & unequal & u3 & 0.6511 & 0.7745 & 0.7753 & 0.7737 & 0.6968 & 0.9374 & 0.7436 & 0.5380 \\
\bottomrule
\end{tabular}
\end{sidewaystable}

%% file: tables/table_a1_part2.tex
\begin{sidewaystable}[!p]
\centering
\caption{Full configuration matrix, California Housing (three-seed mean test RMSE; lower is better). (300k budgets)..}
\label{tab:full-cal-b}
  \footnotesize
  \setlength{\tabcolsep}{4.0pt}
  \renewcommand{\arraystretch}{1.06}
\begin{tabular}{@{}lll r r r r r r r r@{}}
\toprule
Budget & Alloc. & Stage & Task-loss & PSC & Prop. & FedFish. & Auto-FA & TIES & Ens. & Cent. \\
\midrule
300k & equal & t0 & 0.5925 & 0.8282 & 0.8297 & 0.8297 & 0.7171 & 0.8953 & 0.7562 & 0.5405 \\
300k & equal & u1 & 0.6847 & 0.8261 & 0.8289 & 0.8287 & 0.7239 & 0.9090 & 0.7519 & 0.5319 \\
300k & equal & u2 & 0.6899 & 0.8338 & 0.8376 & 0.8375 & 0.7277 & 0.9377 & 0.7586 & 0.5389 \\
300k & equal & u3 & 0.6839 & 0.8290 & 0.8318 & 0.8316 & 0.7288 & 0.9399 & 0.7459 & 0.5345 \\
300k & unequal & t0 & 0.5923 & 0.8318 & 0.8333 & 0.8332 & 0.7206 & 0.9149 & 0.7421 & 0.5415 \\
300k & unequal & u1 & 0.6750 & 0.8176 & 0.8216 & 0.8210 & 0.7076 & 0.9123 & 0.7485 & 0.5381 \\
300k & unequal & u2 & 0.6829 & 0.8182 & 0.8219 & 0.8205 & 0.7082 & 0.8845 & 0.7349 & 0.5404 \\
300k & unequal & u3 & 0.6849 & 0.8303 & 0.8361 & 0.8331 & 0.7219 & 0.9445 & 0.7550 & 0.5340 \\
\bottomrule
\end{tabular}
\end{sidewaystable}

%% file: tables/table_a2_part1.tex
\begin{sidewaystable}[!p]
\centering
\caption{Full configuration matrix, Communities and Crime (three-seed mean test RMSE; lower is better). (20k and 100k budgets)..}
\label{tab:full-com}
  \footnotesize
  \setlength{\tabcolsep}{4.0pt}
  \renewcommand{\arraystretch}{1.06}
\begin{tabular}{@{}lll r r r r r r r r@{}}
\toprule
Budget & Alloc. & Stage & Task-loss & PSC & Prop. & FedFish. & Auto-FA & TIES & Ens. & Cent. \\
\midrule
20k & equal & t0 & 0.1571 & 0.1606 & 0.1606 & 0.1627 & 0.1591 & 0.1679 & 0.1605 & 0.1528 \\
20k & equal & u1 & 0.1571 & 0.1601 & 0.1601 & 0.1621 & 0.1586 & 0.1691 & 0.1605 & 0.1530 \\
20k & equal & u2 & 0.1570 & 0.1598 & 0.1599 & 0.1618 & 0.1577 & 0.1671 & 0.1601 & 0.1513 \\
20k & equal & u3 & 0.1571 & 0.1599 & 0.1601 & 0.1618 & 0.1579 & 0.1660 & 0.1603 & 0.1534 \\
20k & unequal & t0 & 0.1571 & 0.1605 & 0.1605 & 0.1626 & 0.1595 & 0.1679 & 0.1608 & 0.1526 \\
20k & unequal & u1 & 0.1576 & 0.1604 & 0.1603 & 0.1625 & 0.1592 & 0.1689 & 0.1606 & 0.1544 \\
20k & unequal & u2 & 0.1570 & 0.1600 & 0.1598 & 0.1621 & 0.1583 & 0.1683 & 0.1603 & 0.1510 \\
20k & unequal & u3 & 0.1569 & 0.1598 & 0.1596 & 0.1621 & 0.1581 & 0.1670 & 0.1605 & 0.1523 \\
100k & equal & t0 & 0.1527 & 0.1556 & 0.1556 & 0.1566 & 0.1568 & 0.1621 & 0.1563 & 0.1521 \\
100k & equal & u1 & 0.1532 & 0.1555 & 0.1555 & 0.1564 & 0.1561 & 0.1637 & 0.1566 & 0.1557 \\
100k & equal & u2 & 0.1527 & 0.1549 & 0.1550 & 0.1561 & 0.1557 & 0.1628 & 0.1564 & 0.1570 \\
100k & equal & u3 & 0.1530 & 0.1552 & 0.1553 & 0.1564 & 0.1551 & 0.1606 & 0.1562 & 0.1549 \\
100k & unequal & t0 & 0.1528 & 0.1553 & 0.1552 & 0.1564 & 0.1570 & 0.1646 & 0.1562 & 0.1501 \\
100k & unequal & u1 & 0.1548 & 0.1571 & 0.1570 & 0.1579 & 0.1581 & 0.1642 & 0.1575 & 0.1543 \\
100k & unequal & u2 & 0.1539 & 0.1560 & 0.1559 & 0.1573 & 0.1569 & 0.1614 & 0.1569 & 0.1581 \\
100k & unequal & u3 & 0.1536 & 0.1556 & 0.1555 & 0.1569 & 0.1562 & 0.1634 & 0.1566 & 0.1545 \\
\bottomrule
\end{tabular}
\end{sidewaystable}

%% file: tables/table_a2_part2.tex
\begin{sidewaystable}[!p]
\centering
\caption{Full configuration matrix, Communities and Crime (three-seed mean test RMSE; lower is better). (300k budgets)..}
\label{tab:full-com-b}
  \footnotesize
  \setlength{\tabcolsep}{4.0pt}
  \renewcommand{\arraystretch}{1.06}
\begin{tabular}{@{}lll r r r r r r r r@{}}
\toprule
Budget & Alloc. & Stage & Task-loss & PSC & Prop. & FedFish. & Auto-FA & TIES & Ens. & Cent. \\
\midrule
300k & equal & t0 & 0.1522 & 0.1551 & 0.1550 & 0.1556 & 0.1566 & 0.1621 & 0.1556 & 0.1563 \\
300k & equal & u1 & 0.1522 & 0.1545 & 0.1544 & 0.1549 & 0.1554 & 0.1616 & 0.1541 & 0.1584 \\
300k & equal & u2 & 0.1521 & 0.1541 & 0.1541 & 0.1547 & 0.1545 & 0.1620 & 0.1544 & 0.1579 \\
300k & equal & u3 & 0.1517 & 0.1536 & 0.1536 & 0.1543 & 0.1541 & 0.1599 & 0.1546 & 0.1559 \\
300k & unequal & t0 & 0.1523 & 0.1553 & 0.1552 & 0.1558 & 0.1607 & 0.1615 & 0.1552 & 0.1575 \\
300k & unequal & u1 & 0.1528 & 0.1552 & 0.1551 & 0.1555 & 0.1589 & 0.1600 & 0.1551 & 0.1592 \\
300k & unequal & u2 & 0.1528 & 0.1547 & 0.1546 & 0.1553 & 0.1602 & 0.1599 & 0.1546 & 0.1571 \\
300k & unequal & u3 & 0.1526 & 0.1549 & 0.1548 & 0.1556 & 0.1594 & 0.1627 & 0.1548 & 0.1563 \\
\bottomrule
\end{tabular}
\end{sidewaystable}

%% file: tables/table_a3_part1.tex
\begin{sidewaystable}[!p]
\centering
\caption{Full configuration matrix, Adult (three-seed mean test accuracy; higher is better). (20k and 100k budgets)..}
\label{tab:full-adult}
  \footnotesize
  \setlength{\tabcolsep}{4.0pt}
  \renewcommand{\arraystretch}{1.06}
\begin{tabular}{@{}lll r r r r r r r r@{}}
\toprule
Budget & Alloc. & Stage & Task-loss & PSC & Prop. & FedFish. & Auto-FA & TIES & Ens. & Cent. \\
\midrule
20k & equal & t0 & 0.8570 & 0.8552 & 0.8535 & 0.8521 & 0.8481 & 0.8411 & 0.8493 & 0.8595 \\
20k & equal & u1 & 0.8527 & 0.8536 & 0.8515 & 0.8503 & 0.8482 & 0.8430 & 0.8499 & 0.8556 \\
20k & equal & u2 & 0.8572 & 0.8565 & 0.8541 & 0.8529 & 0.8496 & 0.8417 & 0.8538 & 0.8577 \\
20k & equal & u3 & 0.8559 & 0.8569 & 0.8553 & 0.8551 & 0.8514 & 0.8429 & 0.8514 & 0.8591 \\
20k & unequal & t0 & 0.8557 & 0.8564 & 0.8549 & 0.8529 & 0.8493 & 0.8439 & 0.8495 & 0.8577 \\
20k & unequal & u1 & 0.8551 & 0.8549 & 0.8521 & 0.8519 & 0.8492 & 0.8399 & 0.8488 & 0.8566 \\
20k & unequal & u2 & 0.8557 & 0.8545 & 0.8522 & 0.8527 & 0.8469 & 0.8411 & 0.8506 & 0.8570 \\
20k & unequal & u3 & 0.8562 & 0.8551 & 0.8549 & 0.8533 & 0.8505 & 0.8379 & 0.8509 & 0.8596 \\
100k & equal & t0 & 0.8549 & 0.8502 & 0.8446 & 0.8459 & 0.8463 & 0.8313 & 0.8340 & 0.8552 \\
100k & equal & u1 & 0.8543 & 0.8508 & 0.8464 & 0.8475 & 0.8485 & 0.8332 & 0.8361 & 0.8534 \\
100k & equal & u2 & 0.8560 & 0.8537 & 0.8490 & 0.8503 & 0.8495 & 0.8343 & 0.8393 & 0.8547 \\
100k & equal & u3 & 0.8530 & 0.8519 & 0.8474 & 0.8496 & 0.8491 & 0.8369 & 0.8401 & 0.8531 \\
100k & unequal & t0 & 0.8551 & 0.8502 & 0.8457 & 0.8496 & 0.8491 & 0.8267 & 0.8344 & 0.8542 \\
100k & unequal & u1 & 0.8561 & 0.8538 & 0.8513 & 0.8525 & 0.8521 & 0.8328 & 0.8398 & 0.8553 \\
100k & unequal & u2 & 0.8542 & 0.8508 & 0.8489 & 0.8504 & 0.8489 & 0.8319 & 0.8418 & 0.8547 \\
100k & unequal & u3 & 0.8556 & 0.8536 & 0.8485 & 0.8495 & 0.8478 & 0.8317 & 0.8387 & 0.8559 \\
\bottomrule
\end{tabular}
\end{sidewaystable}

%% file: tables/table_a3_part2.tex
\begin{sidewaystable}[!p]
\centering
\caption{Full configuration matrix, Adult (three-seed mean test accuracy; higher is better). (300k budgets)..}
\label{tab:full-adult-b}
  \footnotesize
  \setlength{\tabcolsep}{4.0pt}
  \renewcommand{\arraystretch}{1.06}
\begin{tabular}{@{}lll r r r r r r r r@{}}
\toprule
Budget & Alloc. & Stage & Task-loss & PSC & Prop. & FedFish. & Auto-FA & TIES & Ens. & Cent. \\
\midrule
300k & equal & t0 & 0.8558 & 0.8509 & 0.8383 & 0.8454 & 0.8497 & 0.8197 & 0.8333 & 0.8530 \\
300k & equal & u1 & 0.8506 & 0.8482 & 0.8403 & 0.8439 & 0.8468 & 0.8207 & 0.8321 & 0.8504 \\
300k & equal & u2 & 0.8547 & 0.8516 & 0.8462 & 0.8499 & 0.8512 & 0.8303 & 0.8328 & 0.8512 \\
300k & equal & u3 & 0.8523 & 0.8514 & 0.8474 & 0.8496 & 0.8495 & 0.8352 & 0.8371 & 0.8510 \\
300k & unequal & t0 & 0.8577 & 0.8537 & 0.8478 & 0.8503 & 0.8512 & 0.8307 & 0.8368 & 0.8543 \\
300k & unequal & u1 & 0.8495 & 0.8469 & 0.8420 & 0.8461 & 0.8493 & 0.8240 & 0.8302 & 0.8519 \\
300k & unequal & u2 & 0.8519 & 0.8497 & 0.8440 & 0.8493 & 0.8522 & 0.8287 & 0.8346 & 0.8545 \\
300k & unequal & u3 & 0.8512 & 0.8485 & 0.8459 & 0.8485 & 0.8484 & 0.8121 & 0.8347 & 0.8525 \\
\bottomrule
\end{tabular}
\end{sidewaystable}